\documentclass[11pt,a4paper]{article}

\RequirePackage[top=12mm,bottom=12mm,left=30mm,right=30mm,head=12mm,includeheadfoot]{geometry}
\RequirePackage{tocloft}

\RequirePackage[nottoc,notlot,notlof]{tocbibind}

\RequirePackage{titlesec}
\titlespacing*{\section}{0pt}{1.8\baselineskip}{\baselineskip}

\RequirePackage[utf8]{inputenc}

\RequirePackage{doi}

\RequirePackage{amsmath}

\RequirePackage{hyperref}

\RequirePackage{lineno}

\RequirePackage{fancyhdr}
\makeatletter
\let\ps@plain\ps@fancy
\makeatother

\RequirePackage{xcolor}
\definecolor{scipostdeepblue}{HTML}{002B49}
\definecolor{scipostblue}{HTML}{0019A2}

\RequirePackage{graphicx}

\RequirePackage{cite}

\RequirePackage[width=.90\textwidth]{caption}

\newcommand*\patchAmsMathEnvironmentForLineno[1]{%
    \expandafter\let\csname old#1\expandafter\endcsname\csname #1\endcsname
    \expandafter\let\csname oldend#1\expandafter\endcsname\csname end#1\endcsname
    \renewenvironment{#1}%
    {\linenomath\csname old#1\endcsname}%
    {\csname oldend#1\endcsname\endlinenomath}}%
\newcommand*\patchBothAmsMathEnvironmentsForLineno[1]{%
    \patchAmsMathEnvironmentForLineno{#1}%
    \patchAmsMathEnvironmentForLineno{#1*}}%
\AtBeginDocument{%
    \patchBothAmsMathEnvironmentsForLineno{equation}%
    \patchBothAmsMathEnvironmentsForLineno{align}%
    \patchBothAmsMathEnvironmentsForLineno{flalign}%
    \patchBothAmsMathEnvironmentsForLineno{alignat}%
    \patchBothAmsMathEnvironmentsForLineno{gather}%
    \patchBothAmsMathEnvironmentsForLineno{multline}%
}

\hypersetup{
    colorlinks,
    linkcolor={red!50!black},
    citecolor={blue!50!black},
    urlcolor={blue!80!black}
}

\usepackage[T1]{fontenc}
\usepackage[bitstream-charter]{mathdesign}
\DeclareSymbolFont{usualmathcal}{OMS}{cmsy}{m}{n}
\DeclareSymbolFontAlphabet{\mathcal}{usualmathcal}

\fancypagestyle{SPstyle}{
\fancyhf{}
\lhead{}
\rhead{}

\fancyfoot[C]{\textbf{\thepage}}
}

\usepackage{booktabs,tabularx,array,listings,upquote,accsupp}
\usepackage{algorithm,algpseudocode}
\usepackage{tikz}
\usepackage{pgfplots,pgfplotstable}
\pgfplotsset{compat=1.18}
\pgfplotsset{
  mqplot/.style={
    scale only axis,width=55mm,height=39mm,
    axis line style={draw=mqink,line width=.45pt},
    axis on top=false,tick align=inside,tick pos=both,
    tick style={draw=mqink,line width=.38pt},major tick length=2.6pt,
    minor tick length=1.5pt,minor y tick num=0,
    tick label style={font=\footnotesize,text=mqink},
    label style={font=\small,text=mqink},
    every axis title/.style={at={(0,1)},anchor=south west,
      yshift=2pt,inner sep=0pt,font=\sffamily\bfseries\small,text=mqink},
    legend style={font=\footnotesize,draw=none,fill=none,
        cells={anchor=west},inner sep=1pt,row sep=.35pt},
    legend cell align=left,clip mode=individual
  },
  mqcurve/.style={line width=.92pt,color=mqblue,mark=*,mark size=1.55pt},
  mqpeer/.style={line width=.75pt,color=mqteal,densely dotted,mark=diamond*,
    mark size=2.05pt,mark options={solid,fill=white,line width=.78pt}}
}

\usetikzlibrary{arrows.meta,calc,positioning,shapes.geometric,shapes.misc,fit,backgrounds,decorations.pathreplacing,decorations.markings,patterns}
\definecolor{mqink}{HTML}{1F2A37}
\definecolor{mqgray}{HTML}{6B7280}
\definecolor{mqblue}{HTML}{34678F}
\definecolor{mqblueL}{HTML}{C7D9E7}
\definecolor{mqteal}{HTML}{3B7758}
\definecolor{mqsage}{HTML}{BCD0B8}
\definecolor{mqlav}{HTML}{7860A6}
\definecolor{mqlavL}{HTML}{D8CEE9}
\definecolor{mqrose}{HTML}{B34F77}
\definecolor{mqroseL}{HTML}{EFCDD8}
\definecolor{mqivory}{HTML}{F7F1E1}
\definecolor{mqreed}{HTML}{95722B}
\definecolor{mqreedL}{HTML}{E9DDB9}
\colorlet{mqmist}{mqivory}
\colorlet{mqamber}{mqrose}
\colorlet{mqred}{mqreed}
\colorlet{mqviolet}{mqlav}
\colorlet{mqgreen}{mqteal}

\tikzset{
  mq/label/.style={font=\sffamily\footnotesize,text=mqink},
  mq/small/.style={font=\sffamily\scriptsize,text=mqink},
  mq/tiny/.style={font=\sffamily\fontsize{6.2}{7.2}\selectfont,text=mqink},
  mq/title/.style={font=\sffamily\bfseries\footnotesize,text=mqink},
  mq/panel/.style={font=\sffamily\bfseries\small,text=mqink,inner sep=0pt,anchor=north west},
  mq/term/.style={font=\sffamily\footnotesize,text=mqink,inner sep=1pt},
  mq/year/.style={font=\sffamily\bfseries\footnotesize,text=mqink,inner sep=1pt},
  mq/line/.style={draw=mqink,line width=.6pt,line cap=round,line join=round},
  mq/soft/.style={draw=mqgray,line width=.4pt},
  mq/tag/.style={font=\sffamily\bfseries\scriptsize,text=white,fill=mqink,rounded corners=.6mm,inner xsep=1.4mm,inner ysep=.7mm},
  mq/code/.style={font=\ttfamily\scriptsize,text=mqink},
  mq/arrow/.style={-{Stealth[length=1.6mm,width=1.3mm]},line width=.5pt,draw=mqink},
  mq/axis/.style={-{Stealth[length=1.5mm,width=1.2mm]},line width=.45pt,draw=mqgray},
  mq/ket/.style={draw=mqblue,fill=mqblueL!70,line width=.55pt,rounded corners=.14em,minimum width=1.55em,minimum height=1.15em,inner sep=.08em,text=mqink},
  mq/bra/.style={mq/ket,fill=mqblue!48},
  mq/op/.style={draw=mqrose,fill=mqroseL!85,line width=.55pt,rounded corners=.14em,minimum width=1.55em,minimum height=1.15em,inner sep=.08em,text=mqink},
  mq/wide/.style={minimum width=3.9em},
  mq/sv/.style={draw=mqteal,fill=mqsage!80,line width=.55pt,diamond,minimum size=1.25em,inner sep=0pt,text=mqink},
  mq/leg/.style={draw=mqink,line width=.55pt,line cap=round},
  mq/bond/.style={draw=mqteal,line width=1.05pt,line cap=round},
  mq/idx/.style={font=\scriptsize,text=mqgray,inner sep=.09em},
  mq/cut/.style={draw=mqreed,line width=.5pt,dash pattern=on 1.5pt off 1.2pt},
}
\newenvironment{mqdiagram}[1][]{%
  \begin{tikzpicture}[x=1em,y=1em,baseline={([yshift=-.55ex]current bounding box.center)},#1]}{%
  \end{tikzpicture}}

\definecolor{mqink}{HTML}{1F2A37}
\definecolor{mqgray}{HTML}{6B7280}
\definecolor{mqblue}{HTML}{34678F}
\definecolor{mqteal}{HTML}{3B7758}
\definecolor{mqivory}{HTML}{F7F1E1}

\definecolor{mqcodebg}{HTML}{F1F3F5}
\definecolor{mqcodefg}{HTML}{202B33}
\definecolor{mqcodegreen}{HTML}{286C36}
\definecolor{mqcodeblue}{HTML}{185ABD}
\definecolor{mqcodecyan}{HTML}{006A7B}
\definecolor{mqcodeamber}{HTML}{955600}
\definecolor{mqcodered}{HTML}{BB2D35}
\definecolor{mqcodecomment}{HTML}{65717D}
\lstdefinestyle{codebase}{basicstyle=\ttfamily\small\color{mqcodefg},
  backgroundcolor=\color{mqcodebg},frame=single,framerule=0pt,
  rulecolor=\color{mqcodebg},framesep=6pt,xleftmargin=2em,xrightmargin=0pt,
  commentstyle=\itshape\color{mqcodecomment},stringstyle=\color{mqcodeamber},
  captionpos=t,aboveskip=.6em,belowskip=.4em}
\lstdefinestyle{terminal}{style=codebase,language={},numbers=none}
\lstdefinestyle{pysource}{style=codebase,language=Python,numbers=left,
  numberstyle=\tiny\sffamily\color{mqgray},numbersep=10pt,
  keywordstyle=\color{mqcodegreen},
  morekeywords=[2]{State,Circuit,Density,MPS,MPO,OperatorMPO,Truncation,DmrgOptions,
    UnitCellIPEPS,PEPS,IPEPS,moments,fourth_moment,pauli_expectation,robustness,
    depolarize,apply,dmrg,tdvp,tebd_xxz,dmrg_u1,tebd_u1,tdvp_u1,noise_scan,measure,
    sre2,witness2,evolve,ctmrg_density},
  keywordstyle=[2]\color{mqcodeblue}}
\lstdefinestyle{output}{language={},numbers=none,basicstyle=\ttfamily\small\color{mqink},
  xleftmargin=2em,frame=leftline,framerule=1.4pt,rulecolor=\color{mqteal},
  backgroundcolor=\color{mqcodebg},framesep=5pt,aboveskip=.2em,belowskip=.6em}
\DeclareRobustCommand{\MagicQ}{\mbox{\BeginAccSupp{method=escape,ActualText=MagicQ}%
  \normalfont\sffamily\bfseries Magic\ensuremath{\mathcal{Q}}\EndAccSupp{}}}
\newcommand{\mqversion}{0.7.0}
\newcommand{\mqlegacyversion}{0.1.1}
\edef\mqtag{https://github.com/MagicQ-Project/MagicQ/releases/tag/v\mqversion}
\edef\mqlegacytag{https://github.com/MagicQ-Project/MagicQ/releases/tag/v\mqlegacyversion}
\edef\mqnotes{https://github.com/MagicQ-Project/MagicQ/blob/v\mqversion/docs/paper/technical-details.md}
\providecommand{\ket}[1]{|#1\rangle}
\providecommand{\bra}[1]{\langle #1|}
\usetikzlibrary{quantikz2}
\tikzset{mqgate/.style={draw=black, fill=white, line width=0.4pt,
  inner xsep=-2pt, inner ysep=-1.5pt, minimum size=1.15em}}
\providecommand{\Tr}{\operatorname{Tr}}
\ExplSyntaxOn
\tl_new:N \l__mq_code_tl
\tl_new:N \l__mq_colons_tl
\tl_set:Nx \l__mq_colons_tl { \c_colon_str \c_colon_str }
\cs_generate_variant:Nn \tl_replace_all:Nnn { NVn }
\DeclareDocumentCommand \code { m }
  {
    \tl_set:Nn \l__mq_code_tl {#1}
    \tl_replace_all:Nnn \l__mq_code_tl { / } { / \allowbreak }
    \tl_replace_all:Nnn \l__mq_code_tl { \_ } { \textunderscore \allowbreak }
    \tl_replace_all:NVn \l__mq_code_tl \l__mq_colons_tl { :: \allowbreak }
    \texttt { \l__mq_code_tl }
  }
\ExplSyntaxOff

\hypersetup{
    pdftitle={MagicQ: a high-performance library for studying quantum magic in pure and mixed many-body states},
    pdfauthor={Han-Ze Li, Xianquan Yan, Yu-Jun Zhao, Yi-Rui Zhang, Shuo Liu, Ching Hua Lee, Jian-Xin Zhong}
}

\usepackage{array,etoolbox}
\apptocmd{\thebibliography}{\setlength{\itemsep}{2pt}\setlength{\parsep}{0pt}}{}{}
\titlespacing*{\section}{0pt}{1.25\baselineskip}{.65\baselineskip}
\titlespacing*{\subsection}{0pt}{1\baselineskip}{.45\baselineskip}
\begin{document}

\pagestyle{SPstyle}

\begin{center}{\Large \textbf{\color{scipostdeepblue}{
\MagicQ{}: a high-performance library for studying quantum magic\\ in pure and mixed many-body states
}}}\end{center}

\begin{center}\textbf{
Han-Ze Li\textsuperscript{1,2$\ast$},
Xianquan Yan\textsuperscript{2,3$\ast$},
Yu-Jun Zhao\textsuperscript{4,1,2$\ast$},\\
Yi-Rui Zhang\textsuperscript{1$\ast$},
Shuo Liu\textsuperscript{5},
Ching Hua Lee\textsuperscript{2$\dagger$} and
Jian-Xin Zhong\textsuperscript{1$\ddagger$}
}\end{center}

\begin{center}
{\bf 1} Institute for Quantum Science and Technology, Shanghai University,\\
Shanghai 200444, China
\\
{\bf 2} Department of Physics, National University of Singapore, Singapore 117551
\\
{\bf 3} Department of Computer Science, National University of Singapore, Singapore 117417
\\
{\bf 4} School of Physics and Optoelectronics, Xiangtan University, Xiangtan 411105, China
\\
{\bf 5} Department of Physics, Princeton University, Princeton, NJ 08544, USA
\\[\baselineskip]
{\small $\ast$ These four authors contributed equally to this work.}
\\[0.4\baselineskip]
{\small Corresponding authors:}\\
$\dagger$ \href{mailto:phylch@nus.edu.sg}{\small phylch@nus.edu.sg}\,,\quad
$\ddagger$ \href{mailto:jxzhong@shu.edu.cn}{\small jxzhong@shu.edu.cn}
\end{center}

\section*{\color{scipostdeepblue}{Abstract}}
\textbf{\boldmath{%
We present \MagicQ{}, an open-source library for quantifying quantum magic (nonstabilizerness) in pure and mixed many-body states. With a few lines of Python, users can compute stabilizer R\'enyi entropies and Bell magic, evaluate mixed-state witnesses or calculate the robustness of magic for small systems. The multithreaded C++17 core is optimized for standard CPUs. For larger systems, \MagicQ{} evaluates magic directly from matrix-product states and density operators without constructing the full state vector or density matrix. Its tensor-network methods let users find ground states, track the spread of magic in spin chains and simulate two-dimensional lattices. Optional GPU acceleration covers Pauli moments, tensor contractions and time evolution.
}}

\vspace{10pt}
\noindent\rule{\textwidth}{1pt}
\tableofcontents
\noindent\rule{\textwidth}{1pt}
\vspace{10pt}

\section{Introduction}\label{sec:intro}

A pure stabilizer state can be prepared from a computational basis state using only Clifford gates. The Hadamard gate \(H\), the phase gate \(S\) and the controlled-NOT (CNOT) gate generate the Clifford group. Stabilizer states underlie many quantum error-correcting codes~\cite{shor1995,steane1996,gottesman1997}, including surface codes~\cite{kitaev2003,fowler2012}. Any circuit that initializes stabilizer states, applies Clifford gates and measures Pauli operators can be simulated efficiently on a classical computer~\cite{gottesman1998,aaronson2004,dehaene2003,anders2006,gidney2021}. A pure state outside the stabilizer set is called a magic (or nonstabilizer) state, and a mixed state has magic when it cannot be written as a convex mixture of pure stabilizer states~\cite{veitch,howard}. Both states and channels can supply magic~\cite{chitambar2019,seddon2019}. Magic is distinct from entanglement, which for a stabilizer state is determined by its stabilizer group~\cite{fattal2004,hamma2005}. For example, the Bell state \((|00\rangle+|11\rangle)/\sqrt{2}\), prepared from \(|00\rangle\) by \(H\) and a CNOT gate, is maximally entangled yet has zero magic. Two successive non-Clifford \(T\) gates act as \(S\) and thus preserve stabilizer states.

No finite-dimensional code that detects single-qubit errors admits a universal set of transversal gates~\cite{eastin2009}. Many fault-tolerant architectures use relatively inexpensive Clifford operations and implement non-Clifford gates, such as the \(T\) gate, by injecting magic states~\cite{gottesman1999,knill2005,campbell2017} purified by distillation~\cite{bravyi2005,bravyi2012,litinski2019} or prepared by cultivation~\cite{gidney2024}. Experiments have prepared and distilled logical magic states~\cite{postler2022,ye2023,gupta2024,salesrodriguez2025}, and magic measures bound the overhead of these protocols~\cite{howard,wang2020bounds,beverland2020}. For qudits of odd prime dimension, magic is linked to negativity of the discrete Wigner function~\cite{wootters1987,gross2006,veitch2012,mari2012} and to contextuality~\cite{howard2014}. The relation between contextuality and Wigner negativity is different for qubits~\cite{raussendorf2017}.

Non-Clifford resources also control the cost of classical simulation. Stabilizer-rank~\cite{bravyi2016trading,bravyi2016gosset,bravyi2019}, quasiprobability~\cite{pashayan2015,pashayan2022} and Pauli-propagation~\cite{rall2019,rudolph2025} methods can simulate circuits with a fixed number of non-Clifford gates in polynomial time. The cost can grow exponentially as that number increases. Measures such as the robustness of magic and the stabilizer extent bound the runtime of specific simulators~\cite{howard,seddon2021}. Magic can also increase the sample complexity of direct fidelity estimation~\cite{leone2023fidelity}, and stabilizer entropies can be estimated experimentally from randomized or Bell-basis measurements~\cite{oliviero2022measuring,bell,haug2024algorithms}.

Measures of magic complement entanglement~\cite{amico2008} in characterizing quantum many-body states~\cite{liu2022manybody}. In the transverse-field Ising chain, ground-state magic peaks near the quantum critical point~\cite{oliviero2022tfim,liu}. Other studies have examined its scaling at criticality and in conformal field theories~\cite{sarkar2020,white2021,tarabunga2024critical,hoshino2025}. Equilibrium studies also span symmetry-protected topological phases, lattice gauge theories, Rokhsar--Kivelson states and phases with long-range magic~\cite{ellison2021,tarabunga2023,tarabunga2024rk,korbany2025}, alongside frustrated spin chains, Sachdev--Ye--Kitaev models, fermionic systems and gravity~\cite{odavic2023,zhang2025syk,collura2024fermionic,sierant2026fermionic,cao2024}.

Entanglement growth and operator spreading~\cite{calabrese2005,nahum2017,nahum2018} provide two points of comparison for the dynamics of magic. In random circuits, magic and entanglement can saturate at different depths~\cite{turkeshi2025spreading}. Studies of random circuits also address the spread of magic, anticoncentration and saturation~\cite{tirrito2024anticoncentration,zhang2026dynamics,haug2025saturation}. In circuits with a conserved charge, diffusion limits the growth of higher R\'enyi entanglement entropies~\cite{rakovszky2019,znidaric2020}, and magic in the charge-conserving random circuits of Ref.~\cite{xiao} likewise relaxes diffusively at late times. In the XXZ chain, where spin transport is ballistic, diffusive or superdiffusive~\cite{bertini2021,ljubotina2017}, magic growth from a domain-wall state follows ballistic, diffusive or Kardar--Parisi--Zhang scaling~\cite{tirrito2025transport}. Magic dynamics have also been tracked after quenches~\cite{rattacaso2023}, in many-body localized systems~\cite{falcao2025mbl} and in Stark-localized systems, where magic grows slowly~\cite{li2025stark}. In charge-conserving circuits, a state with less initial magic can overtake one with more, producing a nonstabilizerness Mpemba effect~\cite{xiao2026mpemba} analogous to Mpemba crossings in measures of quantum complexity~\cite{aditya2025mpemba}. Anti-flatness of the entanglement spectrum provides a magic-related diagnostic~\cite{tirrito2024flatness}. In the models of Ref.~\cite{zhang2026barrier}, the time between its peak and the maximum rate of entanglement growth distinguishes local entanglement generation from transport.

Non-Clifford gates also play a role in quantum chaos~\cite{leone2021chaos}. Entanglement-spectrum statistics diagnose irreversibility in quantum circuits~\cite{chamon2014}, and inserting even a single \(T\) gate into a random Clifford circuit can induce universal level statistics in the entanglement spectrum~\cite{zhou2020}. Although the Clifford group forms a unitary 3-design~\cite{webb2016,zhu2017}, approximating higher designs or generic random unitaries incurs a quantifiable non-Clifford cost~\cite{haferkamp2023,leone2025cost}. Magic monotones also probe chaotic dynamics~\cite{goto2022}, and a resource theory of scrambling bounds magic generation~\cite{garcia2023}.

Noise can turn a pure state into a mixed state. Experiments on digital quantum processors have simulated interacting topological fermions, interaction-driven chiral dynamics and higher-order topological lattices~\cite{koh2022fermions,koh2022chiral,koh2024higher}, and tracked symmetry-protected topological transitions using imaginary-time evolution and zero-noise extrapolation~\cite{shen2025spt}. Non-Hermitian circuit experiments, ranging from ancilla-based postselection of the skin effect~\cite{shen2025skin} to interacting edge and cluster bursts~\cite{koh2026bursts}, rely on error suppression and mitigation~\cite{li2026mitigation}, such as reusing calibration data across parameterized circuits of fixed layout to correct measured probability distributions~\cite{shen2026reusable}. Noise can make some circuits classically tractable~\cite{noh2020,schuster2024}. Classical simulations~\cite{tindall2024,begusic2024} have reproduced the results of a large experiment on a noisy processor~\cite{kim2023utility}. Magic has been investigated in open and dissipative spin models~\cite{passarelli2025kicked,sticlet2025} and in monitored circuits with measurement-induced transitions~\cite{li2018,skinner2019,gullans2020,fisher2023}. Experiments have observed these transitions on trapped-ion and superconducting processors~\cite{noel2022,koh2023,google2023mipt}. Decoherence can alter the entanglement in these circuits~\cite{liu2023kpz,liu2024structure,liu2024noise,liu2026review}. Magic phase transitions appear in Clifford+\(T\), hybrid and measurement-only monitored circuits~\cite{bejan2024,fux2024,tarabunga2025measurement}, while in monitored Gaussian fermions the transition appears in subleading logarithmic corrections to magic~\cite{tirrito2025monitored}. Experiments on noisy quantum hardware have estimated magic directly~\cite{niroula2024} and observed a localized magic Mpemba crossing~\cite{li2026mpemba}. Even in an isolated pure chain, a block entangled with the rest of the chain has a mixed state.

We apply \MagicQ{} to critical Ising chains~\cite{liu}, charge-conserving random circuits~\cite{xiao}, magic spreading in Haar-random circuits~\cite{turkeshi2025spreading}, localized magic Mpemba relaxation~\cite{li2026mpemba}, mixed-state diagnostics for noisy chains and subsystems, and gradient optimization of variational circuits. In long-range charge-conserving circuits we also compute the entanglement asymmetry~\cite{ares2023}. Entanglement asymmetry measures symmetry breaking. It can reveal symmetry restoration and quantum Mpemba crossings~\cite{ares2025review,yu2025symmetry,rylands2024,joshi2024}, including in symmetric random circuits~\cite{liu2024mpemba,turkeshi2025mpemba,li}.

For pure states, the stabilizer R\'enyi entropies~\cite{leone} vanish exactly on stabilizer states. They depend on the expectation values of Pauli strings, the tensor products of single-qubit Pauli operators. These values form the Pauli spectrum~\cite{turkeshi2025pauli}. The second-order entropy is related to the Clifford-orbit average of multifractal flatness in the computational basis~\cite{turkeshi2023flatness}. Whether stabilizer entropies are monotones depends on the R\'enyi index and the allowed operations~\cite{haug2023monotones,leone2024monotone}, and they have an operational interpretation~\cite{bittel2025}. Applied directly to a mixed state, these pure-state expressions can conflate magic with mixedness, so mixed states need separate criteria, as in entanglement theory~\cite{peres1996,horodecki2009,guhne2009}. \par A state has magic if and only if its robustness of magic~\cite{howard} exceeds one. Computing it involves an optimization over the vertices of the stabilizer polytope~\cite{heinrich2019}. Their number grows faster than exponentially with the number of qubits. Dedicated algorithms have computed exact values for arbitrary states of up to seven qubits~\cite{hamaguchi2024}. The solver in \MagicQ{} supports up to three qubits. Pauli-moment witnesses~\cite{haug} cost less to evaluate. A positive value certifies magic. A non-positive value is inconclusive. Other mixed-state monotones and criteria have also been proposed~\cite{warmuz2024,liu2026triangle,tarabunga2025asymmetry}.

An \(n\)-qubit state vector contains \(2^{n}\) complex amplitudes and a density matrix has \(4^{n}\) entries. Large state-vector simulations can distribute the amplitudes over several computers~\cite{deraedt2007,haner2017,jones2019quest}. Summing over all \(4^{n}\) Pauli strings still takes \(O(n4^{n})\) arithmetic operations when accelerated by fast Walsh--Hadamard transforms~\cite{xorfwht,hadamag}.

HadaMAG.jl~\cite{hadamag} evaluates magic measures on dense state vectors, while quantum Monte Carlo~\cite{liu,tarabunga2025bellqmc,ding2025} and Pauli-Markov chains on tensor networks~\cite{tarabunga2023} estimate stabilizer entropies in larger many-body models. Matrix-product states~\cite{orus2014,cirac2021} also give access to Pauli-basis expansions, stabilizer structure, mutual magic and the interplay between magic and entanglement~\cite{tarabunga2024pauli,lami2024unveiling,tarabunga2025mutual,frau2024}. \MagicQ{} combines exact replica contractions with independent samples from the Pauli distribution. Other approaches estimate magic with neural-network states~\cite{mello2024nn,sinibaldi2025} or combine Clifford circuits with tensor networks~\cite{masotllima2024,mello2024,qian2024,liu2024camps}, while general libraries for quantum circuits~\cite{qiskit2024,luo2020yao}, exact diagonalization~\cite{quspin}, tensor networks~\cite{itensor,hauschild2018,tenpy2024,gray2018quimb}, differentiable circuits and tensor networks~\cite{liao2019diff,zhang2023tc,tcng}, and Pauli-string dynamics~\cite{loizeau2025} prepare the states and operators needed for such studies.

\MagicQ{} exposes its multithreaded C++17 library through Python. On a CPU, the Python package requires only NumPy~\cite{numpy2020}. The moment routines read \MagicQ{} state objects or suitably aligned, contiguous NumPy arrays without copying the input. Optional backends use CuPy~\cite{cupy2017} for NVIDIA CUDA transforms and tensor contractions, and PyTorch~\cite{paszke2019pytorch} for reverse-mode automatic differentiation across dense observables and finite tensor-network sweeps~\cite{liao2019diff}. \par Users can prepare pure states with quantum circuits and evolve matrix-product states using time-evolving block decimation (TEBD)~\cite{vidal2003,vidal2004,white2004,daley2004} and the two-site time-dependent variational principle (TDVP)~\cite{haegeman2011,haegeman2016,paeckel2019}. Ground states of gapped local chains admit compact matrix-product approximations~\cite{hastings2007,verstraete2006}. \MagicQ{} provides two-site density matrix renormalization group (DMRG) solvers~\cite{white1992,white1993,schollwock2011} on open chains, including fixed-magnetization \(U(1)\) charge sectors~\cite{singh2010,singh2011,weichselbaum2012}. On two-dimensional square lattices, it supports finite projected entangled-pair states (PEPS)~\cite{verstraete2004peps,verstraete2008,stoudenmire2012} and periodic unit cells contracted with directional corner-transfer-matrix renormalization group (CTMRG) environments~\cite{nishino1996}. Users can apply noise channels and partial traces to density operators in dense or matrix-product form~\cite{verstraete2004mpdo,zwolak2004,cheng2021}.

For dense states, \MagicQ{} groups Pauli strings by the qubits they flip. The XOR-shifted fast Walsh--Hadamard transform (XOR-FWHT)~\cite{xorfwht} and related methods~\cite{hadamag} apply a classical transform~\cite{walsh1923,shanks1969,fino1976} to each group. A full Pauli decomposition yields \(4^n\) coefficients~\cite{hantzko2024,jones2024pauli,georges2025}. Algorithm~\ref{alg:paired} instead accumulates moments one group at a time. For each nonzero shift, Hermiticity halves the transform length for both state vectors and density matrices. \par
\begin{figure}[!b]
\centering
\includegraphics[width=\linewidth]{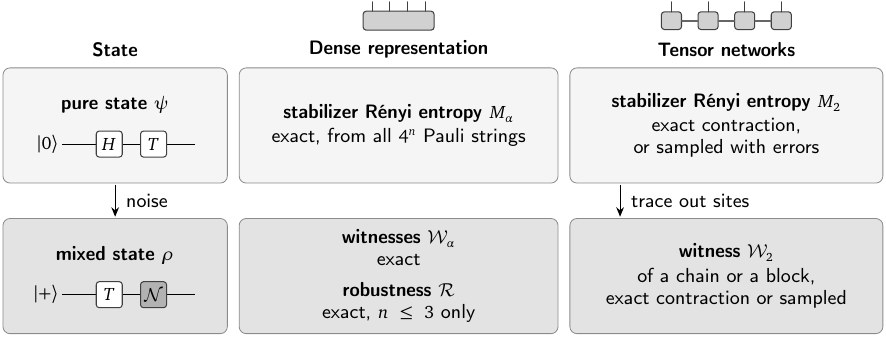}
\caption{Magic diagnostics for pure and mixed qubit states. The columns show the methods available for dense states and tensor networks. Noise or a partial trace can turn a pure state into a mixed state. The exact robustness solver supports up to three qubits.}
\label{fig:workflow}
\end{figure}

 On open chains, \MagicQ{} computes moments by exact replica contraction~\cite{haug2023mps} or perfect Pauli sampling~\cite{sampling,ferris2012}. It reports discarded weights during evolution and statistical uncertainties for sampled quantities. Eigenvalue checks can reveal loss of positivity after truncation~\cite{werner2016}. Mixed-state diagnostics include Pauli-moment witnesses~\cite{haug}, robustness of magic, purity-corrected Bell magic~\cite{bell} and qutrit mana~\cite{veitch}. Figure~\ref{fig:workflow} summarizes the choices for qubits.

Sections~\ref{sec:install} and~\ref{sec:program} cover installation and the first example. The appendices give the numerical checks~\cite{peng2011,sandve2013,wilkinson2016}.

\section{Getting started}
\label{sec:start}

\subsection{Installation}
\label{sec:install}

The examples use \href{https://pypi.org/project/magicq/0.7.0/}{\MagicQ{}~\mqversion{}} and Python~3.9 or later. The prebuilt package includes the C++17 core, and \code{pip} installs NumPy automatically. The source code is on \href{https://github.com/MagicQ-Project/MagicQ}{GitHub}\footnote{\url{https://github.com/MagicQ-Project/MagicQ}}.

\smallskip\noindent\textbf{Terminal.} On macOS or Linux, create a virtual environment in your project directory and install \MagicQ{} from PyPI.
\begin{lstlisting}[style=terminal]
python3 -m venv .venv
source .venv/bin/activate
python -m pip install magicq==0.7.0
\end{lstlisting}
On Windows, use Command Prompt and replace the first two lines with \verb|py -m venv .venv| and \verb|.venv\Scripts\activate.bat|. Keep the last line unchanged.

\smallskip\noindent\textbf{Jupyter or Colab.} In a notebook, run this cell instead of the terminal commands.
\begin{lstlisting}[style=terminal]
%pip install magicq==0.7.0
\end{lstlisting}

\smallskip\noindent\textbf{Verification.} Start \code{python} in the same terminal or run this code in a new notebook cell.
\begin{lstlisting}[style=pysource]
import magicq as mq
print(mq.__version__, mq.diagnostics()["cpu"])
\end{lstlisting}
The output \code{0.7.0 True} confirms the version and CPU support. No GPU is required. If Python cannot find \code{magicq}, check that the virtual environment is active or that you installed the package in the current notebook kernel.

\subsection{First program}
\label{sec:program}

Apply a \(T\) gate to one qubit in \(\ket{+}\), measure its magic and then add 20\% depolarizing noise. The last two lines test whether the resulting mixed state still has magic.
\par\noindent
\begin{minipage}{\linewidth}
\begin{lstlisting}[style=pysource]
import math
import magicq as mq

psi = mq.State.plus(1)
mq.Circuit(1).t(0).apply(psi)    # prepare T|+>
print(f"<X>      = {mq.pauli_expectation(psi, 1, 0):.6f}")
print(f"M2       = {mq.moments(psi).sre2:.6f} bits")

rho = mq.Density.pure(psi)
rho.depolarize(0, 0.2)    # 20% depolarizing noise
print(f"log2 RoM = {math.log2(mq.robustness(rho)):.6f}")
print(f"W2       = {mq.moments(rho).witness2:.6f} bits")
\end{lstlisting}
\end{minipage}
\par
\noindent\textbf{Output}
\par\noindent
\begin{minipage}{\linewidth}
\begin{lstlisting}[style=output]
<X>      = 0.707107
M2       = 0.415037 bits
log2 RoM = 0.178072
W2       = -0.127706 bits
\end{lstlisting}
\end{minipage}
\par
The first two numbers give the expectation of \(X\) and the stabilizer entropy \(M_2\) of the pure state. After noise, the positive logarithm of the robustness (\code{log2 RoM}) confirms that the state still has magic. The negative witness (\code{W2}) alone is inconclusive.

\paragraph{Pure state.}
For a pure single-qubit state with Pauli expectation values \(r_P=\bra{\psi}P\ket{\psi}\), the second stabilizer R\'enyi entropy~\cite{leone} simplifies to \(M_2=-\log_2[(1+r_X^4+r_Y^4+r_Z^4)/2]\). In \code{pauli\_expectation(psi, 1, 0)}, the bit masks \code{1} and \code{0} select \(X\) on qubit~0. For \(T\ket{+}\), \(r_X=r_Y=1/\sqrt{2}\) and \(r_Z=0\), giving \(M_2=\log_2(4/3)\approx0.415037\)~bits. Adding a second \(T\) gate in the circuit
\(\ket{0}\,\mbox{\begin{quantikz}[
  baseline={([yshift=-.5ex]current bounding box.center)},
  column sep=0.45em, row sep=0pt]
 & \gate[style={mqgate}]{H} & \gate[style={mqgate}]{T} & \gate[style={mqgate}]{T} &
\end{quantikz}}\,S\ket{+}\)
returns \(M_2\) to zero because \(T^2=S\) is a Clifford gate.

\paragraph{Mixed state.}
Calling \code{rho.depolarize(0, 0.2)} applies \(\rho\mapsto(1-p)\rho+p\,\mathbb 1/2\) at \(p=0.2\), shrinking the Bloch vector by \(1-p=0.8\). The final two lines print the base-2 logarithm of the robustness of magic~\cite{howard} and the second-order Pauli-moment witness~\cite{haug}. The exact value \(\mathcal R=0.8\sqrt{2}\) gives \(\log_2\mathcal R\approx0.178072\), in agreement with the program.

While the \code{State} and \code{Density} constructors copy their input arrays, \code{moments} and \code{fourth\_moment} can also read aligned, C-contiguous \code{complex128} NumPy arrays without copying them. Both routines release Python's global interpreter lock during C++ execution, so an input array passed to either function must not be modified until the call returns. Concurrent access that mutates an owned \MagicQ{} object raises \code{ConcurrentAccessError}.

\section{Pure and mixed states}
\label{sec:first}
The noisy qubit in Section~\ref{sec:program} has magic even though its witness is negative. The geometry of one- and two-qubit states helps explain this result.

\subsection{From pure states to density matrices}
\label{sec:foundations}
A pure state is described by a unit vector \(\ket\psi\), whereas a statistical ensemble or an entangled subsystem requires a density matrix \(\rho=\sum_kp_k\ket{\psi_k}\bra{\psi_k}\) with probabilities \(p_k\ge0\) summing to one. Any valid density matrix is Hermitian and positive semidefinite, with unit trace. The state is pure if and only if \(\Tr\rho^{2}=1\). For a single qubit, the coherent superposition \(\ket+\) and the equal mixture of \(\ket0\) and \(\ket1\) have identical diagonal populations, yet only \(\ket+\) carries off-diagonal coherence \(\rho_{01}\) and unit purity. Tracing out one qubit of the Bell pair \((\ket{00}+\ket{11})/\sqrt2\) leaves the other in the maximally mixed state with purity \(1/2\).

\begin{figure}[tb]
\centering
\includegraphics{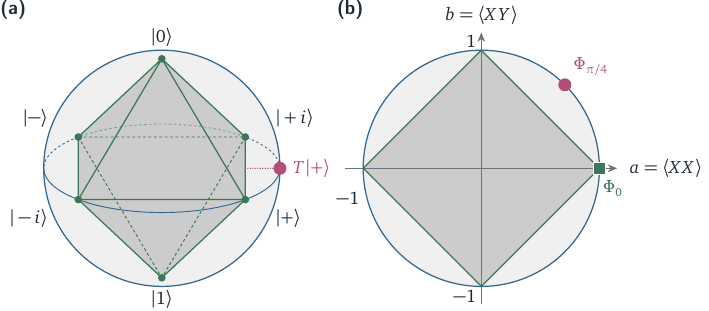}
\caption{Stabilizer polytopes for one and two qubits. (a)~Single-qubit Bloch ball (light gray), the inscribed octahedron of stabilizer mixtures (dark gray) and the pure magic state \(T\ket+\) (rose). (b)~Two-qubit disk \(a^{2}+b^{2}\le1\) for the family \(\rho(a,b)\) defined in the text, showing its stabilizer diamond \(|a|+|b|\le1\) (dark gray), the stabilizer Bell state \(\Phi_0\) and the entangled magic state \(\Phi_{\pi/4}\) (rose).}
\label{fig:bloch}
\end{figure}

Every single-qubit density matrix expands in the Pauli basis as
\begin{equation}
\rho=\tfrac12\bigl(\mathbb 1+r_XX+r_YY+r_ZZ\bigr),
\label{eq:bloch}
\end{equation}
where \(\mathbf r=(r_X,r_Y,r_Z)\) is the real Bloch vector of expectation values \(r_X=\Tr(\rho X)\) and similarly for \(Y\) and \(Z\). The density matrix is positive semidefinite if and only if \(|\mathbf r|\le1\). Its purity is \((1+|\mathbf r|^{2})/2\). Pure states lie on the Bloch sphere and mixed states lie inside it. Because the six pure stabilizer states \(\ket\pm\), \(\ket{\pm i}\), \(\ket0\) and \(\ket1\) sit at \(\pm\hat x\), \(\pm\hat y\) and \(\pm\hat z\), their convex mixtures form the inscribed octahedron \(|r_X|+|r_Y|+|r_Z|\le1\)~\cite{bravyi2005} shown in Fig.~\ref{fig:bloch}(a). A single-qubit state therefore has magic if and only if its Bloch vector lies outside this octahedron. In particular, \(T\ket+\) from Section~\ref{sec:program} has \(\mathbf r=(1,1,0)/\sqrt2\) and \(|r_X|+|r_Y|+|r_Z|=\sqrt2>1\).

Fifteen Pauli expectation values specify a general two-qubit state. To visualize the boundary between stabilizer mixtures and magic states, consider the two-parameter family
\[
\rho(a,b)=\tfrac14\bigl[II+ZZ+a\,(XX-YY)+b\,(XY+YX)\bigr],
\]
where \(XX=X\otimes X\) and similarly for the remaining strings. Aside from the identity, its only nonzero expectations are \(\langle ZZ\rangle=1\), \(a=\langle XX\rangle=-\langle YY\rangle\) and \(b=\langle XY\rangle=\langle YX\rangle\), so each single-qubit marginal is maximally mixed. Positivity restricts \((a,b)\) to the unit disk \(a^{2}+b^{2}\le1\) in Fig.~\ref{fig:bloch}(b), whose boundary consists of maximally entangled pure states \(\ket{\Phi_\varphi}=(\ket{00}+\mathrm e^{\mathrm i\varphi}\ket{11})/\sqrt2\) with \(a=\cos\varphi\) and \(b=\sin\varphi\). \par A CNOT gate with a control qubit in \((\mathbb 1+aX+bY)/2\) and a target qubit in \(\ket0\) implements the Clifford encoding \(\ket0\mapsto\ket{00}\), \(\ket1\mapsto\ket{11}\) and maps the single-qubit state onto \(\rho(a,b)\). Because \(\ket0\) is a stabilizer state and CNOT is a Clifford gate, this encoding maps stabilizer mixtures to stabilizer mixtures. Applying a second CNOT and tracing out the target inverts the map while also preserving stabilizer mixtures. Consequently, \(\rho(a,b)\) is a stabilizer mixture if and only if \(|a|+|b|\le1\), forming the inscribed diamond in Fig.~\ref{fig:bloch}(b). The stabilizer Bell state \(\ket{\Phi_0}\) at \((1,0)\) sits at a vertex of this diamond, whereas \(\ket{\Phi_{\pi/4}}\) at \((1/\sqrt2,1/\sqrt2)\) lies outside it and has magic. The two states have the same single-qubit marginals and the same entanglement.

\subsection{Selecting a magic diagnostic}
\label{sec:onequbit}
For an \(n\)-qubit state \(\rho\), \MagicQ{} builds its Pauli-moment diagnostics from the expectation values \(r_P=\Tr(\rho P)\), where \(P\in\{I,X,Y,Z\}^{\otimes n}\) runs over all \(4^{n}\) Pauli strings and \(r_I=1\). With \(d=2^{n}\), the purity \(U=\Tr\rho^{2}\) and normalized fourth moment \(F\) are
\begin{align}
U&=\frac1d\sum_P r_P^{2},\label{eq:purity}\\
F&=\frac1d\sum_P r_P^{4},\label{eq:fourth}
\end{align}
For pure states (\(U=1\)), the second stabilizer R\'enyi entropy~\cite{leone} is
\begin{equation}
M_2=-\log_2 F,
\label{eq:m2}
\end{equation}
which vanishes if and only if the pure state is a stabilizer state. For mixed states, \(-\log_2F\) can be positive even for a stabilizer mixture. The maximally mixed single-qubit state \(\mathbb 1/2\) sits at the center of the stabilizer octahedron yet has \(U=F=1/2\) and \(-\log_2F=1\). Table~\ref{tab:choose} lists the diagnostics available in \MagicQ{} for each type of state.

The robustness of magic~\cite{howard},
\begin{equation}
\mathcal R(\rho)=\min\sum_i|x_i|,
\label{eq:rom}
\end{equation}
minimizes the \(\ell_1\) weight over all real decompositions \(\rho=\sum_ix_i\sigma_i\) into pure \(n\)-qubit stabilizer states \(\sigma_i\). Since \(\sum_i x_i=1\), \(\mathcal R(\rho)=1\) if and only if \(\rho\) belongs to the stabilizer polytope, and \(\mathcal R(\rho)>1\) whenever \(\rho\) has magic. For \(n=1\), the octahedron geometry yields \(\mathcal R=\max(1,|r_X|+|r_Y|+|r_Z|)\). For \(n=2\) and \(3\), \code{robustness} solves the linear program over all 60 or 1080 pure stabilizer vertices, accepting a solution only when both the primal residual and the duality gap lie below fixed tolerances. Because the vertex count grows super-exponentially with \(n\)~\cite{heinrich2019,hamaguchi2024}, \code{robustness} raises an error for \(n>3\).

For arbitrary \(n\), \MagicQ{} evaluates the second-order witness of Ref.~\cite{haug},
\begin{equation}
\mathcal W_2=\log_2\frac{U^{3}}{F}.
\label{eq:w2}
\end{equation}
When \(U=1\), \(\mathcal W_2\) reduces to \(M_2\). For mixed states it provides a one-sided test and need not be monotonic under free operations. If \(\mathcal W_2\) is positive by more than the numerical or statistical uncertainty, \(\rho\) lies outside the stabilizer polytope. A result of \(\mathcal W_2\le0\) is inconclusive. Both \code{moments(psi)} and \code{moments(rho)} return \(U\), \(F\), \code{sre2}, \code{witness2}, and the Pauli-weight histograms \code{weight\_second} and \code{weight\_fourth}. For a density matrix, \code{moments(rho).sre2} stores the purity-adjusted ratio \(\log_2(U/F)\)~\cite{haug}, which does not certify mixed-state magic. Mixed-state tests should instead inspect \code{witness2}, or the higher-order and filtered witnesses in \code{mixed\_witnesses}. For qutrits, \code{mana\_qutrit\_state} and \code{mana\_qutrit} evaluate discrete Wigner negativity~\cite{veitch,veitch2012}.
\begin{table}[tb]
\centering
\caption{Choosing a magic diagnostic.}
\label{tab:choose}
\small\begin{tabular}{@{}>{\raggedright\arraybackslash}p{29mm}>{\raggedright\arraybackslash}p{45mm}>{\raggedright\arraybackslash}p{66mm}@{}}
\toprule
Input & Diagnostic & Interpretation\\
\midrule
pure qubits & \(M_2\)~\eqref{eq:m2}, \code{sre2} & zero exactly on stabilizer states\\
mixed qubits (up to three) & \(\mathcal R\)~\eqref{eq:rom}, \code{robustness} & one on stabilizer mixtures, larger otherwise\\
mixed qubits & \(\mathcal W_2\)~\eqref{eq:w2}, \code{witness2} & positive values certify magic\\
qutrits & mana~\cite{veitch}, \code{mana\_qutrit} & positive values certify magic\\
\bottomrule
\end{tabular}
\end{table}

On the pure two-qubit boundary \(\ket{\Phi_\varphi}\) of Fig.~\ref{fig:bloch}(b), the nonzero expectations \(r_{II}=r_{ZZ}=1\), \(r_{XX}=-r_{YY}=a\) and \(r_{XY}=r_{YX}=b\) yield \(F=(2+2a^{4}+2b^{4})/4\). Running \code{Circuit(2).h(0).t(0).cnot(0, 1)} on \(\ket{00}\) prepares \(\ket{\Phi_{\pi/4}}\) with \(F=3/4\) and \(M_2=\log_2(4/3)\approx0.415037\)~bits. This is the same entropy as for \(T\ket+\), since CNOT is a Clifford gate. Omitting \code{.t(0)} prepares the stabilizer Bell state \(\ket{\Phi_0}\) with \(M_2=0\).

\subsection{Noise thresholds}
\label{sec:falseneg}
Depolarizing \(\ket{T}=T\ket{+}\) produces \(\rho(p)=(1-p)\ket{T}\bra{T}+p\,\mathbb 1/2\), equivalent to applying \(X\), \(Y\) or \(Z\) with probability \(q/3\) each at total Pauli error rate \(q=3p/4\). The nonzero Bloch components shrink to \(r_X=r_Y=(1-p)/\sqrt2\). Writing \(s=(1-p)^{2}\) in Eqs.~\eqref{eq:purity} and~\eqref{eq:fourth} gives \(U=(1+s)/2\) and \(F=(2+s^{2})/4\), so Eqs.~\eqref{eq:rom} and~\eqref{eq:w2} simplify to
\begin{align}
\log_2\mathcal R&=\log_2\max\bigl(1,\sqrt2\,(1-p)\bigr),\label{eq:romT}\\
\mathcal W_2&=\log_2\frac{(1+s)^{3}}{4+2s^{2}}.\label{eq:w2T}
\end{align}
More generally, when independent depolarizing channels of strength \(p\) act on every qubit at the end of a circuit, each Pauli expectation value of weight \(w\) is damped by \((1-p)^w\). The function \code{noise\_scan} uses the weight histograms from a single pure-state Pauli transform to evaluate \(\mathcal W_2(p)\) across an entire array of noise strengths at once. Below we compare that scan with direct \code{robustness} calls and Eq.~\eqref{eq:romT}.
\par\noindent
\begin{minipage}{\linewidth}
\begin{lstlisting}[style=pysource]
import numpy as np
import magicq as mq

psi = mq.State.plus(1)
mq.Circuit(1).t(0).apply(psi)
p = np.array([0.0, 0.1, 0.2, 0.3, 0.5])
scan = mq.noise_scan(psi, p, device="cpu")
print("   p    log2 RoM   formula       W2")
for x, w in zip(p, scan.witness2):
    rho = mq.Density.pure(psi)
    rho.depolarize(0, float(x))
    r = np.log2(mq.robustness(rho))
    theory = np.log2(max(1, np.sqrt(2) * (1 - x)))
    print(f"{x:5.2f} {r:10.4f} {theory:9.4f} {w:8.4f}")
\end{lstlisting}
\begin{lstlisting}[style=output]
   p    log2 RoM   formula       W2
 0.00     0.5000    0.5000   0.4150
 0.10     0.3480    0.3480   0.1587
 0.20     0.1781    0.1781  -0.1277
 0.30     0.0000    0.0000  -0.4376
 0.50     0.0000    0.0000  -1.0786
\end{lstlisting}
\end{minipage}
\par
The loop rebuilds \(\rho\) from \code{psi} at each noise rate. Calling \code{depolarize} repeatedly on the same density matrix would compose the channels, producing a cumulative error rate \(1-(1-p_1)(1-p_2)\) after two calls. When noise acts between gates rather than only at the end, apply each channel at its position in the circuit.

\begin{figure}[tb]
\centering
\includegraphics{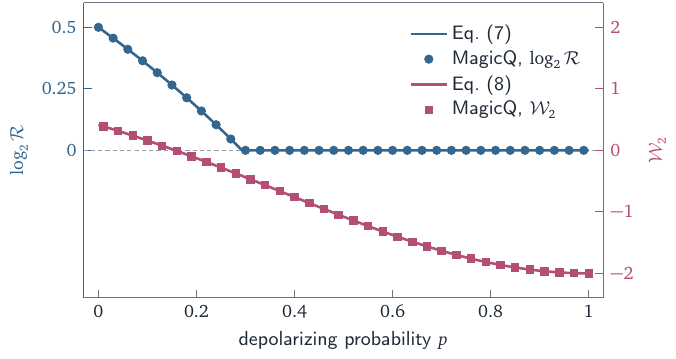}
\caption{\MagicQ{} values (markers) of \(\log_2\mathcal R\) (left axis) and \(\mathcal W_2\) (right axis) for the depolarized \(T\) state, with Eqs.~\eqref{eq:romT} and~\eqref{eq:w2T} as lines. Between \(p\approx0.1566\) and \(p\approx0.2929\) the state is magic while \(\mathcal W_2<0\).}
\label{fig:noise}
\end{figure}

Figure~\ref{fig:noise} compares both quantities across \(p\). The witness \(\mathcal W_2\) crosses zero at \(p\approx0.1566\), whereas \(\mathcal R\) remains above unity until the Bloch vector enters the stabilizer octahedron at \(p=1-1/\sqrt2\approx0.2929\). Between these thresholds, the state retains magic that \(\mathcal W_2\) fails to certify.
The witness can also be inconclusive for a block of spins entangled with the rest of a chain (Section~\ref{sec:mpo}). For other mixed-state tests, \MagicQ{} provides higher-order and filtered witnesses~\cite{haug} via \code{mq.mixed\_witnesses}, purity-corrected Bell magic~\cite{bell} via \code{mq.mixed\_bell\_magic} and qutrit mana~\cite{veitch,veitch2012} via \code{mq.mana\_qutrit}.

\section{Dense Pauli moments}
\label{sec:kernel}
Evaluating \(M_2\) and \(\mathcal W_2\) via Eqs.~\eqref{eq:purity} and~\eqref{eq:fourth} requires summing \(r_P^{2}\) and \(r_P^{4}\) over all \(4^{n}\) Pauli strings. When an \(n\)-qubit state is represented densely as a length-\(d\) state vector (\(d=2^{n}\)) or a \(d\times d\) density matrix, \MagicQ{} computes these sums deterministically, exact up to floating-point rounding.
\subsection{Pauli strings in families}
\label{sec:densexample}
\MagicQ{} partitions the \(4^{n}\) Pauli strings into \(d\) bit-flip families indexed by an \(n\)-bit mask \(x\). Set bits of \(x\) mark the qubits carrying \(X\) or \(Y\), which flip computational-basis states. Within family \(x\), strings differ only by a second \(n\)-bit mask \(z\) marking the qubits carrying \(Z\) or \(Y\) (so a qubit set in both masks carries \(Y\)). We write binary masks with qubit~0 on the right, so \(x=01\) flips qubit~0 of a two-qubit register. Let \(S_x\) denote the sum of \(r_P^{4}\) over the \(d\) strings in family \(x\).

For \(\ket{\Phi_{\pi/4}}\) of Fig.~\ref{fig:bloch}(b), all expectations in the single-flip families \(x=01\) and \(x=10\) vanish because \(\ket{00}\) and \(\ket{11}\) differ on both qubits, whereas a generic two-qubit state populates all four families. In family \(x=00\), only \(r_I=r_{Z_0Z_1}=1\) are nonzero, giving \(S_{00}=2\). In family \(x=11\), \(r_{X_0X_1}=r_{Y_0X_1}=r_{X_0Y_1}=1/\sqrt2\) and \(r_{Y_0Y_1}=-1/\sqrt2\), giving \(S_{11}=1\). Dividing by \(d=4\) yields \(F=(S_{00}+S_{11})/4=3/4\) and \(M_2=\log_2(4/3)\), matching Section~\ref{sec:onequbit}.

The following example selects the family \(x=11\) with the binary mask \code{0b11}. The loop varies \(z\) while keeping \(x\) fixed. A single call to \code{moments} then sums over all four families.
\par\noindent
\begin{minipage}{\linewidth}
\begin{lstlisting}[style=pysource]
import magicq as mq

psi = mq.State.zero(2)
mq.Circuit(2).h(0).t(0).cnot(0, 1).apply(psi)
row = [mq.pauli_expectation(psi, 0b11, z) for z in range(4)]
print("z = 00 01 10 11")
print("signed:", *(f"{r:.6f}" for r in row))
m = mq.moments(psi)
print(f"F = {m.fourth_moment:.6f}")
print(f"M2 = {m.sre2:.6f} bits")
\end{lstlisting}
\begin{lstlisting}[style=output]
z = 00 01 10 11
signed: 0.707107 0.707107 0.707107 -0.707107
F = 0.750000
M2 = 0.415037 bits
\end{lstlisting}
\end{minipage}
\par
The signed row lists \(r_{11,z}\) for \(z=00,01,10,11\), corresponding to \(X_0X_1\), \(Y_0X_1\), \(X_0Y_1\) and \(Y_0Y_1\).
\subsection{One transform per family}
\label{sec:xor}
Label computational basis states by integers \(b\in\{0,\dots,d-1\}\) whose \(j\)-th bit records the state of qubit~\(j\). Because any Pauli string in family \(x\) maps \(\ket b\) to \(\ket{b\oplus x}\) up to a phase (with \(\oplus\) denoting bitwise XOR), its expectation value depends only on the shifted diagonal
\begin{equation}
D_x(b)=\rho_{b,\,b\oplus x},
\label{eq:diagonal}
\end{equation}
and Appendix~\ref{app:dense} verifies that
\begin{equation}
r_{x,z}=\mathrm i^{|x\wedge z|}\sum_b(-1)^{b\cdot z}D_x(b),
\label{eq:xorfwht}
\end{equation}
where \(|x\wedge z|\) counts the qubits carrying \(Y\) and \(b\cdot z\) is the parity of the bits shared by \(b\) and \(z\). On a pure state, \(D_x(b)=\psi_b\psi^{*}_{b\oplus x}\) is read directly from the state vector without forming \(\rho\). For a fixed family \(x\), the sum over \(b\) in Eq.~\eqref{eq:xorfwht} is a fast Walsh--Hadamard transform (FWHT) of \(D_x\), computing the expectations for all \(d\) masks \(z\) together in \(n\) stages of \(d/2\) butterflies. Evaluating one family takes \(O(nd)\) operations, lowering the total cost across all \(d\) families from \(O(8^n)\) for direct string enumeration to \(O(n4^n)\). Summing \(S_x=\sum_z r_{x,z}^4\) over families yields
\begin{equation}
F=\frac1d\sum_xS_x,
\label{eq:familysum}
\end{equation}
and \(U\) follows analogously from the squares \(r_{x,z}^{2}\).

This family decomposition builds on the pure-state XOR-FWHT of Eq.~(3) in Ref.~\cite{xorfwht} and the related state-vector transform in Eqs.~(12)--(13) of Ref.~\cite{hadamag}. Combining the same XOR shift with the classical FWHT~\cite{walsh1923,shanks1969,fino1976} decomposes arbitrary matrices, including density matrices, into Pauli strings~\cite{georges2025}. Grouping Pauli strings for Walsh--Hadamard transforms also accelerates amortized Monte Carlo sampling of Pauli strings~\cite{xiao2026sampling}, a stochastic task distinct from the deterministic summation over all \(4^{n}\) strings performed here. \MagicQ{} transforms one family at a time. When individual coefficients are required in C++, \code{pauli\_blocks} passes each signed row \(r_{x,\cdot}\) to a callback. The streaming routine uses \(24\cdot2^{n}\) bytes of workspace. Storing all \(4^{n}\) coefficients would take \(8\cdot4^{n}\) bytes.
\subsection{Paired half blocks from Hermiticity}
\label{sec:paired}
In the diagonal family \(x=0\), the populations \(D_0(b)=\rho_{bb}\) are real and their full-length transform yields all \(Z\)-string expectations, including \(r_I=1\). For every nonzero family \(x\neq0\), Hermiticity of \(\rho\) implies
\begin{equation}
D_x(b\oplus x)=\overline{D_x(b)},
\label{eq:hermitian}
\end{equation}
grouping the \(d\) entries of \(D_x\) into \(d/2\) complex-conjugate pairs. To keep one representative per pair, \MagicQ{} chooses the lowest set bit of \(x\) as the pivot \(q\). Because paired indices \(b\) and \(b\oplus x\) differ at bit~\(q\), the half-sized subset \(K=\{b:b_q=0\}\) contains exactly one member of each pair. Deleting bit~\(q\) from \(b\in K\) (shifting higher bits down by one place) defines an \((n-1)\)-bit index \(b'\in\{0,\dots,d/2-1\}\), and deleting bit~\(q\) from \(z\) defines \(z'\). The half-length transform
\begin{equation}
h_x(z')=\sum_{b\in K}(-1)^{b'\cdot z'}D_x(b)
\label{eq:half}
\end{equation}
is a complex FWHT of length \(d/2\) whose entries each yield two Pauli expectations in family~\(x\). The two masks \(z\) sharing a given \(z'\) differ only in \(z_q\), and Appendix~\ref{app:paired} shows that their coefficients are \(\pm a_{z'}\) and \(\pm c_{z'}\) with \(a_{z'}=2\operatorname{Re}h_x(z')\) and \(c_{z'}=2\operatorname{Im}h_x(z')\). Equation~\eqref{eq:xorfwht} fixes the signs, which drop out of \(r_{x,z}^{2}\) and \(r_{x,z}^{4}\). For \(\ket{\Phi_{\pi/4}}\) at \(x=11\), the pivot is \(q=0\) and \(K=\{00,10\}\). The conjugate pair \(\{00,11\}\) has \(D_{11}(00)=u=\mathrm e^{-\mathrm i\pi/4}/2\) and \(D_{11}(11)=\bar u\), while \(\{10,01\}\) vanishes, giving \(h_{11}(0)=h_{11}(1)=u\). Hence \(a_{z'}=1/\sqrt2\) and \(c_{z'}=-1/\sqrt2\), matching the magnitudes printed in Section~\ref{sec:densexample} and yielding \(S_{11}=\sum_{z'}(a_{z'}^{4}+c_{z'}^{4})=1\).

Algorithm~\ref{alg:paired} summarizes how \code{moments} evaluates \(U\) and \(F\). Here \(\mathrm{FWHT}_m\) denotes the unnormalized transform \(\hat f(z)=\sum_{b=0}^{2^{m}-1}(-1)^{b\cdot z}f(b)\) of length \(2^{m}\), computed in \(m\) butterfly stages (Appendix~\ref{app:fwht}), with \(x=0\) transformed separately at full length \(2^{n}\).

\begin{algorithm}[H]
\caption{Purity and fourth moment from paired half blocks.}
\label{alg:paired}
\begin{algorithmic}[1]
\Require amplitudes \(\psi_b\) or density matrix \(\rho\) of \(n\) qubits, \(d=2^{n}\)
\Ensure purity \(U\) and fourth moment \(F\) of Eqs.~\eqref{eq:purity} and~\eqref{eq:fourth}
\State \(g\gets\mathrm{FWHT}_n(D_0)\) with \(D_0(b)=\rho_{bb}\) or \(|\psi_b|^{2}\) \Comment{\(g(z)=r_{0,z}\)}
\State \(A_2\gets\sum_zg(z)^{2}\) and \(A_4\gets\sum_zg(z)^{4}\)
\For{\(x=1,\dots,d-1\)}
\State \(q\gets\) lowest set bit of \(x\)
\State \(f(b')\gets D_x(b)\) for \(b'=0,\dots,d/2-1\), where \(b\) is \(b'\) with a zero inserted at bit \(q\)
\State \(h_x\gets\mathrm{FWHT}_{n-1}(f)\)
\State \(a_{z'}\gets2\operatorname{Re}h_x(z')\) and \(c_{z'}\gets2\operatorname{Im}h_x(z')\) for all \(z'\)
\State \(A_2\gets A_2+\sum_{z'}(a_{z'}^{2}+c_{z'}^{2})\) and \(A_4\gets A_4+\sum_{z'}(a_{z'}^{4}+c_{z'}^{4})\)
\EndFor
\State \(U\gets A_2/d\) and \(F\gets A_4/d\)
\end{algorithmic}
\end{algorithm}

Algorithm~\ref{alg:paired} uses the same loop for a state vector and a density matrix. In line~5, it reads \(\psi_b\psi^{*}_{b\oplus x}\) or \(\rho_{b,\,b\oplus x}\). Pairing conjugate entries by Eq.~\eqref{eq:hermitian} in each family \(x\neq0\) halves the transform length to \(d/2\) and uses \((n-1)d/4\) complex butterflies instead of \(nd/2\), a fraction \((n-1)/(2n)\) approaching \(1/2\) for large \(n\) (Appendix~\ref{app:paired}). Accumulating the squares and fourth powers of \(a_{z'}\) and \(c_{z'}\) directly into \(U\), \(F\) and (in \code{moments}) the Pauli-weight histograms \code{weight\_second} and \code{weight\_fourth} keeps per-worker scratch memory at \(O(2^{n})\) without allocating a \(4^{n}\)-element spectrum or an intermediate signed row. When only \(F\) is required, the scalar routine \code{fourth\_moment} fuses radix-4 and radix-8 butterfly stages, folds the fourth-power sum into the final transform stage, processes out-of-cache stages in cache-sized strips to avoid repeated full-array sweeps, and switches to real arithmetic on purely real inputs (see the \href{\mqnotes}{technical notes}). Total arithmetic still scales as \(O(n4^{n})\), and wall-clock speed depends on memory bandwidth, cache locality and thread synchronization alongside butterfly counts, as benchmarked in Section~\ref{sec:performance}.

\subsection{Practical use and parallel cost}
\label{sec:threads}
In Python, \code{moments} returns \(U\), \(F\), \(M_2\) (or \(\log_2(U/F)\) on density matrices), \(\mathcal W_2\) and both Pauli-weight histograms. When only the scalar \(F\) is needed, \code{fourth\_moment} skips purity and histogram accumulation. The function \code{batch\_moments} evaluates stacked state vectors or density matrices on the CPU. To compute a single expectation value, call \code{mq.pauli\_expectation(psi, x, z)}.

The \code{threads} argument of \code{moments} and \code{fourth\_moment} defaults to one worker. Passing a positive integer caps execution at that many CPU threads, whereas \code{threads=0} queries hardware concurrency and OS CPU affinity while keeping small inputs (\(n\le8\) in \code{fourth\_moment}) single-threaded to avoid thread startup costs. For repeated calls to \code{moments} at fixed size, \code{tune\_threads} benchmarks candidate thread counts on the current host. On NVIDIA GPUs, \code{magicq.gpu} and \code{measure} run optional CuPy kernels over the same XOR family partition within a default 256~MiB device scratch limit (verified on pure states up to \(n=18\)), and \code{multi\_gpu} distributes XOR family ranges or sample batches across multiple CUDA devices.

Storing an \(n\)-qubit input takes \(16\cdot2^{n}\) bytes for a \code{complex128} state vector and \(16\cdot4^{n}\) bytes for a density matrix (4~GiB at \(n=14\)). Beyond the input, each CPU worker in \code{moments} allocates one \(8\cdot2^{n}\)-byte complex half-block buffer plus scalar and histogram accumulators. The tests compare the dense kernels with \code{reference\_moments}, which sums the \(4^{n}\) Pauli strings directly in \(O(8^{n})\) operations. For chains with limited entanglement, tensor networks can reduce the cost substantially (Section~\ref{sec:networks}).

\section{Tensor networks}
\label{sec:networks}

A 32-qubit state vector occupies 64~GiB in double precision, even before the transform begins. Many ground states of local spin chains and states prepared by shallow circuits admit a much smaller representation. The key is the amount of entanglement across each cut of the chain.

\subsection{From state vectors to matrix-product states}
\label{sec:mpsintro}

\begin{figure}[htbp]
\centering
\includegraphics{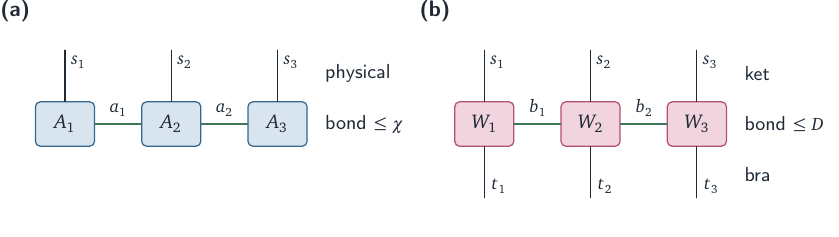}
\caption{Matrix-product diagrams for three sites. (a)~Matrix-product state (MPS) with physical legs \(s_j\) and virtual bonds \(a_j\) of dimension at most \(\chi\). (b)~Matrix-product density operator (MPDO, class \code{MPO}) with ket legs \(s_j\), bra legs \(t_j\) and virtual bonds \(b_j\) of dimension at most \(D\).}
\label{fig:tensors}
\end{figure}

A vector has one index and a matrix has two. A tensor can have any number of indices. On an open chain of \(N\) qubits, a matrix-product state (MPS)~\cite{white1992,ostlund1995,verstraete2008,schollwock2011} factorizes each computational-basis amplitude into a product of site matrices,
\begin{equation}
\psi_{s_1s_2\cdots s_N}=A_1[s_1]\,A_2[s_2]\cdots A_N[s_N],
\label{eq:mps}
\end{equation}
where each physical index \(s_j\in\{0,1\}\) selects a matrix \(A_j[s_j]\) at site~\(j\). Matrix multiplication sums over the bond index shared by neighboring matrices. This sum is called a contraction. The left boundary of \(A_1\) and right boundary of \(A_N\) have dimension one so the product yields a scalar amplitude. In the diagrams of Fig.~\ref{fig:tensors}(a), each box represents a tensor, each open vertical line is a physical leg, and each connected horizontal line is a contracted virtual bond.

The bond dimensions determine the cost of storing and contracting the tensors. We write \(\chi\) for the maximum bond dimension enforced during singular-value truncation, while individual bonds may retain smaller rank. The number of parameters scales as \(O(N\chi^{2})\) instead of \(2^{N}\), and the bond dimension across any cut bounds the Schmidt rank between the two halves of the chain. A product state requires only \(\chi=1\), and a Bell pair requires \(\chi=2\). Whenever a moderate \(\chi\) captures the entanglement across every cut, an MPS compresses the state accurately.

Mixed states on open chains factorize analogously as matrix-product operators (MPOs)~\cite{verstraete2004mpdo,zwolak2004,pirvu2010},
\[
\rho_{s_1\cdots s_N,\,t_1\cdots t_N}=W_1[s_1,t_1]\,W_2[s_2,t_2]\cdots W_N[s_N,t_N],
\]
where each site tensor \(W_j\) carries a ket leg \(s_j\) and a bra leg \(t_j\), and virtual bonds have dimension at most \(D\) (Fig.~\ref{fig:tensors}(b)). In \MagicQ{}, the class \code{MPO} stores density operators. Hamiltonians use \code{OperatorMPO}. Gate application and singular-value truncation rules are detailed in the \href{\mqnotes}{technical notes}. Equation~\eqref{eq:mps} and Fig.~\ref{fig:tensors} number sites from~1, whereas Python calls number them from~0.

\subsection{MPS sampling}
\label{sec:mpsfirst}

We can test the sampling algorithm on a chain whose magic is known exactly. Encode the \(T\) state from Section~\ref{sec:program} across 32 sites. Start from \(\ket{0\cdots0}\), apply \(H\) and \(T\) to site~0, then apply CNOT gates from each site to its right neighbor in turn. This prepares \((\ket{0\cdots0}+\mathrm e^{\mathrm i\pi/4}\ket{1\cdots1})/\sqrt2\). Every spatial cut has Schmidt rank two, so an MPS of bond dimension \(\chi=2\) represents the state without truncation error. Because CNOT gates are Clifford operations, the global entropy remains \(M_2=\log_2(4/3)\approx0.415037\)~bits. We estimate \(M_2\) by perfect Pauli sampling and check it against a contraction of four copies of the state.
\par\noindent
\begin{minipage}{\linewidth}
\begin{lstlisting}[style=pysource]
import magicq as mq

n = 32
psi = mq.MPS.product("0" * n)
circuit = mq.Circuit(n).h(0).t(0)
for i in range(n - 1):
    circuit.cnot(i, i + 1)
info = psi.apply(circuit, mq.Truncation(max_bond=2, cutoff=0))
m = psi.sample_sre2(samples=2000, seed=1)
exact = mq.MPO.pure(psi).replica_moments().sre2
print("bond", info.largest_bond,
      "discarded", info.discarded_weight_sum)
print(f"sampled M2 {m.value:.6f} +/- {m.standard_error:.6f}")
print(f"95% interval [{m.lower_95:.6f}, {m.upper_95:.6f}]")
print(f"exact M2 {exact:.6f}")
\end{lstlisting}
\begin{lstlisting}[style=output]
bond 2 discarded 0.0
sampled M2 0.423236 +/- 0.010816
95% interval [0.365652, 0.483214]
exact M2 0.415037
\end{lstlisting}
\end{minipage}
\par
Passing \code{Truncation(max\_bond=2, cutoff=0)} keeps up to two singular values per bond with zero relative cutoff, and \code{discarded 0.0} confirms that no weight was lost. The function \code{sample\_sre2} avoids enumerating \(4^{32}\) Pauli strings. It evaluates the identity string analytically and draws 2000 non-identity strings independently with probability proportional to \(r_P^{2}\), selecting one site operator at a time from exact conditional probabilities computed by local contractions~\cite{sampling,ferris2012}. It estimates \(F\) by combining the exact identity term with the sample mean of \(r_P^{2}\) over the non-identity draws, returning both a first-order standard error and a distribution-free 95\% Hoeffding interval. For comparison, \code{MPO.pure(psi).replica\_moments()} converts the MPS into a pure density operator and contracts four copies site by site~\cite{haug2023mps}, reproducing the exact value of the stored state up to floating-point rounding.

Converting an MPS to an \code{MPO} can increase the bond dimension from \(\chi\) to \(D=\chi^{2}\). The four-copy contraction requires \(O(D^{4})\) workspace, so it is practical only for small \(\chi\) (Appendix~\ref{app:tnsampling}). Sampling costs \(O(N\chi^{3})\) per string. The required sample size also depends on \(F\). To first order, \(\delta M_2\approx-\delta F/(F\ln2)\), so a fixed absolute uncertainty in \(F\) produces a larger uncertainty in \(M_2\) whenever \(F\) is small. To see how the interval changes, increase \code{samples} from \code{2000} to \code{20000}.

\subsection{Noisy chains}
\label{sec:mpo}

Now initialize site~0 in the noisy \(T\) state of Section~\ref{sec:program} and the remaining eleven spins in \(\ket0\). Apply the same sequence of CNOT gates. The program computes the moments of the entire chain and the robustness of magic for each pair of spins.
\par\noindent
\begin{minipage}{\linewidth}
\begin{lstlisting}[style=pysource]
from itertools import combinations
from math import log2
import magicq as mq

n = 12
psi = mq.State.plus(1)
mq.Circuit(1).t(0).apply(psi)
noisy = mq.Density.pure(psi)
noisy.depolarize(0, 0.2)
zero = mq.Density.pure(mq.State.zero(1))
chain = mq.MPO.product([noisy] + [zero] * (n - 1))
encode = mq.Circuit(n)
for i in range(n - 1):
    encode.cnot(i, i + 1)
info = chain.apply(encode)
m = chain.replica_moments()
pairs = [mq.robustness(chain.reduced([i, j]))
         for i, j in combinations(range(n), 2)]
print(f"bond {info.largest_bond}, purity {m.purity:.2f}, "
      f"W2 {m.witness2:.6f}")
print(f"input log2 RoM {log2(mq.robustness(noisy)):.6f}")
print(f"largest RoM over {len(pairs)} pairs {max(pairs):.6f}")
\end{lstlisting}
\begin{lstlisting}[style=output]
bond 4, purity 0.82, W2 -0.127706
input log2 RoM 0.178072
largest RoM over 66 pairs 1.000000
\end{lstlisting}
\end{minipage}
\par
The CNOT gates preserve the purity \(U=0.82\) and witness \(\mathcal W_2=-0.127706\) of the input. The witness is inconclusive, but the input has \(\log_2\mathcal R=0.178072\) (Section~\ref{sec:falseneg}). Reversing the CNOT gates recovers this magic state using only Clifford operations. The full chain must therefore have magic. Yet all 66 pairs have \(\mathcal R=1\). Tracing out even one spin removes the coherence between \(\ket{0\cdots0}\) and \(\ket{1\cdots1}\), leaving a mixture of computational basis states. \par Use \code{replica\_moments} for the full chain, \code{reduced} for a few selected sites and \code{prefix\_moments} for all blocks starting at site~0.

When \(D\) is too large for deterministic four-copy contraction, \code{sample\_witness2} estimates \(\mathcal W_2\) on a left block by evaluating its purity \(U\) exactly and sampling Pauli strings for \(F/U\), returning a distribution-free Hoeffding interval (Appendix~\ref{app:tnsampling}). An interval lying strictly above zero certifies subsystem magic at 95\% confidence.

The stored \code{MPO} must represent a valid density matrix. Built-in constructors and Kraus channels preserve positivity, as does \code{apply} whenever no singular-value weight is discarded. Operations that discard non-negligible weight are accepted only after a dense eigenvalue check, limiting lossy \code{MPO} truncations to at most eight sites (see the \href{\mqnotes}{technical notes}).

\subsection{Ground-state magic}
\label{sec:dmrg}

The density matrix renormalization group (DMRG)~\cite{white1992,white1993,schollwock2011} approximates the ground state by an MPS. Each sweep optimizes pairs of neighboring tensors along the chain, keeping the bond dimension at most \(\chi\) (see the \href{\mqnotes}{technical notes}). Consider the eight-site open Heisenberg chain,
\begin{equation}
H=\sum_{j=1}^{7}\bigl(S^x_jS^x_{j+1}+S^y_jS^y_{j+1}+\Delta\,S^z_jS^z_{j+1}\bigr),
\label{eq:xxz}
\end{equation}
with spin operators \(S^x_j=X_j/2\), \(S^y_j=Y_j/2\) and \(S^z_j=Z_j/2\) at \(\Delta=1\). Starting from the N\'eel state \(\ket{01010101}\), the program approximates the ground state, estimates its global \(M_2\), and evaluates both the half-chain entanglement entropy and the two-site witness \(\mathcal W_2\) on the central pair (sites~3 and~4).
\par\noindent
\begin{minipage}{\linewidth}
\begin{lstlisting}[style=pysource]
import magicq as mq

h = mq.models.xxz(8, delta=1.0)
run = mq.dmrg(h, chi=16, sweeps=4, tolerance=1e-9, device="cpu")
if not run.raw.sweep_converged:
    raise RuntimeError("Increase the number of sweeps")
m = run.state.sample_sre2(samples=300, seed=12)
print(f"energy {run.energy:.9f}")
print(f"sampled M2 {m.value:.6f} +/- {m.standard_error:.6f}")
print(f"95% interval [{m.lower_95:.6f}, {m.upper_95:.6f}]")
print(f"exact M2 {mq.moments(run.state.state()).sre2:.6f}")
print(f"cut entropy {run.entanglement():.6f}, "
      f"pair W2 {run.magic():.6f}")
\end{lstlisting}
\begin{lstlisting}[style=output]
energy -3.374932599
sampled M2 1.454657 +/- 0.063023
95% interval [1.174799, 1.802194]
exact M2 1.381423
cut entropy 0.659277, pair W2 -2.336517
\end{lstlisting}
\end{minipage}
\par
The ground-state energy matches exact diagonalization of the \(256\times256\) Hamiltonian. For \(N=8\), we can check the estimate by converting the MPS to a state vector with \code{run.state.state()} and summing over all Pauli strings. The result, \(M_2=1.381423\), falls within the interval from 300 samples. The central pair is entangled with the other spins. For this mixed state, \code{run.magic()} gives \(\mathcal W_2=-2.336517\), which is inconclusive. Raising \(\chi\) from 16 to 32 leaves both the energy and \(M_2\) unchanged to the printed digits. Even if the energy has converged, check \(M_2\) and the local witnesses at several bond dimensions.

\subsection{Tensor-network evolution}
\label{sec:tndynamics}

The next example evolves a 12-site N\'eel state with two-site TDVP and second-order TEBD. It also computes the ground-state energy of an eight-site chain in a fixed \(U(1)\) sector and uses CTMRG to obtain the state of one site in a periodic \(1\times2\) iPEPS cell.
\par\noindent
\begin{minipage}{\linewidth}
\begin{lstlisting}[style=pysource]
import numpy as np
import magicq as mq

psi = mq.MPS.product("01" * 6)
h = mq.OperatorMPO.xxz(12)
for run in (mq.tdvp(h, psi, dt=0.025, steps=8),
            mq.tebd_xxz(psi, dt=0.025, steps=8)):
    pair = run.state.reduced([5, 6])
    print(run.times[-1], round(mq.moments(pair).witness2, 6))

u1 = mq.dmrg_u1("01" * 4)
v = np.array([1.0, np.exp(0.25j * np.pi)]) / np.sqrt(2)
a = v.reshape(1, 1, 1, 1, 2)
cell = mq.UnitCellIPEPS(1, 2, [a, a.conj()])
cd = cell.ctmrg_density(0, 0, chi=4, iterations=12)
print(round(u1.sweep_energies[-1], 9), cd.converged,
      round(mq.moments(cd.data).witness2, 6))
\end{lstlisting}
\end{minipage}
\par
This script prints \code{0.2 -0.00186} for two-site TDVP, \code{0.2 -0.001846} for second-order XXZ TEBD, and \code{-3.374932599 True 0.415037} for the \(U(1)\) ground-state energy, CTMRG convergence flag and single-site witness.

\paragraph{TEBD and two-site TDVP.}
For nearest-neighbor XXZ chains, second-order TEBD (\code{tebd\_xxz})~\cite{vidal2004,white2004,daley2004} alternates even- and odd-bond Trotter gates, combining an \(O(\delta t^{2})\) splitting error per unit time with singular-value truncation at bond cap \(\chi\). Two-site TDVP (\code{tdvp})~\cite{haegeman2011,haegeman2016,zaletel2015,paeckel2019} uses Krylov methods to solve the local evolution equations for a Hamiltonian represented by an \code{OperatorMPO}. It allows the bond dimension to grow up to \(\chi\). Projection errors can arise when long-range couplings act on low-rank states such as initial product states, and energy conservation during TDVP does not guarantee accurate reduced density matrices or magic witnesses. To check the result, halve \(\delta t\) at fixed final time. In a separate run, increase \(\chi\) and compare the same observables. Versioned MPS checkpoints and finite TeNPy~\cite{tenpy2024} state imports in \code{magicq.workflows} support restartable runs.

\paragraph{\(U(1)\) charge conservation.}
On open XXZ chains conserving total magnetization, \code{dmrg\_u1}, \code{tdvp\_u1} and \code{tebd\_u1} read the target charge sector from the bit count of an initial binary string and solve the local problems separately in each charge sector~\cite{singh2010,singh2011,weichselbaum2012}. In \code{tebd\_u1}, adjacent half-steps are fused, truncation enforces a single global bond cap across all charge blocks combined, and the final state expands back into a standard dense-bond \code{MPS}, so memory budgets must include that expanded state. On finite 2D grids, \code{PEPS.boundary\_u1} contracts \(I/Z\) strings exactly via a sparse charge frontier whose size can still grow exponentially with lattice width.

\paragraph{Two-dimensional PEPS and CTMRG.}
On two-dimensional square lattices, \MagicQ{} represents finite open grids with \code{PEPS} (\code{tebd\_2d}, \code{full\_update}) and periodic lattices with \code{IPEPS} (for \(C_{4v}\)-symmetric single-site tensors) or \code{UnitCellIPEPS} (for general complex \(L_x\times L_y\) unit cells, including mixed local qudit dimensions)~\cite{verstraete2004peps,verstraete2008,stoudenmire2012,orus2014,cirac2021}. The cost of an exact contraction can grow exponentially with the grid width. On finite grids, \code{PEPS.boundary\_pauli} limits the bond dimension of the boundary MPS to \(\chi_{\mathrm{b}}\). For periodic cells, \code{UnitCellIPEPS.ctmrg\_all} and \code{ctmrg\_density} iterate directional corner transfer matrices~\cite{nishino1996} of environment rank \(\chi_{\mathrm{env}}\) to extract single-site reduced density matrices, and \code{full\_update\_infinite} optimizes the tensors after a two-site XXZ gate in that environment. \par Local singular-value truncation weights in \code{tebd\_2d} depend on tensor gauge, and small alternating-least-squares fit errors or \code{metric\_correction} diagnostics in \code{full\_update\_infinite} do not bound observable errors. Even if the CTMRG \code{residual} is small, check the observable at larger \(\chi_{\mathrm{env}}\). Approximate environments can give reduced density matrices with negative eigenvalues. Inspect \code{min\_eigenvalue} before interpreting the results of \code{moments} or \code{robustness}.

Check convergence in bond dimension, environment size, time step and sweep count separately from sampling uncertainty. The error bars from \code{sample\_sre2} and \code{sample\_witness2} refer to the stored tensors. Workspace limits such as \code{max\_elements} reject contractions that exceed the specified budget.

\section{Many-body applications}
\label{sec:studies}

The examples below use \MagicQ{}~\mqversion{} alongside archived results from release~\mqlegacyversion{} for the Ising ring, charge-conserving circuits and symmetry restoration. The \href{https://github.com/MagicQ-Project/MagicQ/blob/872f05cb455eba8177660ef51ecea80a5731ca05/applications/haar.ipynb}{random-circuit notebook} was added after the release. We use natural logarithms for the periodic ring, entanglement asymmetry and Haar-random circuits, and base two elsewhere. Appendix~\ref{app:studies} gives numerical details.

\subsection{Ising criticality}
\label{sec:liu}

In the one-dimensional transverse-field Ising chain \(H=-\sum_jX_jX_{j+1}-h\sum_jZ_j\), ground-state magic peaks near the quantum phase transition~\cite{oliviero2022tfim,liu}. On open chains of \(N\in\{6,8,10\}\) sites, the script below sweeps \(h\) using two-site DMRG and checks every variational energy against the exact free-fermion sum \(-\sum_{j=1}^{N}\sigma_j(B)\) of the singular values of the bidiagonal matrix \(B_{jj}=h\), \(B_{j,j+1}=1\).
\par\noindent
\begin{minipage}{\linewidth}
\begin{lstlisting}[style=pysource]
import numpy as np
import magicq as mq

fields = np.linspace(0.35, 1.75, 29)
opts = mq.DmrgOptions(
    sweeps=8, krylov_dimension=32, tolerance=1e-11, seed=19,
    truncation=mq.Truncation(max_bond=32, cutoff=1e-14),
)
for n in (6, 8, 10):
    b_diag = np.eye(n, k=1)
    m2, err = [], []
    for h in fields:
        model = mq.OperatorMPO.ising(n, float(h))
        res = mq.dmrg(model, mq.MPS.product("0" * n), opts)
        mat = h * np.eye(n) + b_diag
        sv = np.linalg.svd(mat, compute_uv=False)
        err.append(abs(res.sweep_energies[-1] + sv.sum()))
        m2.append(mq.moments(res.state.state()).sre2 / n)
    k = int(np.argmax(m2))
    print(f"N={n:2d}: peak h={fields[k]:.2f}, "
          f"M2/N={m2[k]:.6f} bits, max_err={max(err):.2e}")
\end{lstlisting}
\end{minipage}
\par
On this grid, \(M_2/N\) peaks at \(h=0.80\) for \(N=6\) and at \(h=0.85\) for \(N=8\) and \(10\), shifted below the infinite-chain critical field \(h=1\)~\cite{pfeuty1970} by open-boundary finite-size effects. Every DMRG energy agrees with the exact singular-value sum within \(5\times10^{-13}\). Once \code{res.state.state()} returns the dense vector, the moment transform costs \(O(N4^{N})\) operations. For longer chains, use \code{res.state.sample\_sre2} directly on the MPS. At small \(h\), mixing nearly degenerate symmetry sectors can change \(M_2\) while barely affecting the energy.

On a periodic ring restricted to the even fermion-parity sector (which has a unique ground state for all \(h>0\)), Ref.~\cite{liu} evaluated the natural-logarithm entropy density \(m_2=-\ln F/N\) by quantum Monte Carlo. Because the even-parity ring maps onto free fermions~\cite{lieb1961,pfeuty1970}, \MagicQ{} instead samples independent Pauli strings using minors of the exact ground-state covariance matrix (Appendix~\ref{app:studiesising}). At \(N=20\) and \(h=1\), \(10^6\) draws (seed~8111) yield \(m_2=0.289807\pm0.000136\).
\begin{figure}[tb]
\centering
\includegraphics{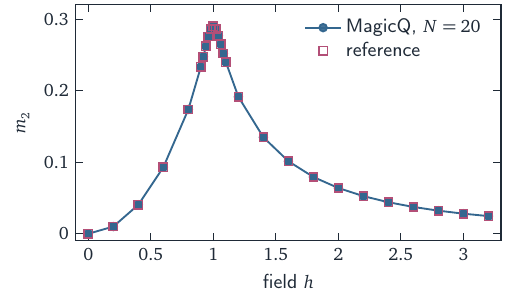}
\caption{Ground-state stabilizer entropy density \(m_2=-\ln F/N\) of the 20-site periodic Ising ring from \(10^{6}\) determinantal draws per field in \MagicQ{} (filled circles), compared with points digitized from Fig.~5(a) of Ref.~\cite{liu} (open diamonds). Statistical error bars are smaller than the markers.}
\label{fig:ising}
\end{figure}
Across all 27 field values from Ref.~\cite{liu}, Fig.~\ref{fig:ising} matches the digitized curve to \(9.5\times10^{-5}\) root-mean-square (rms), while agreeing with exhaustive dense enumeration at \(N=14\) and satisfying Kramers--Wannier duality \(F(1/h)=F(h)\) (Appendix~\ref{app:studiesising}).

\subsection{Charge-conserving circuits}
\label{sec:xiao}

Reference~\cite{xiao} examined how \(U(1)\) charge conservation modifies magic growth in brickwork circuits of two-qubit Haar-random gates commuting with \(Z_j+Z_{j+1}\). Each gate has block dimensions \(1\oplus2\oplus1\) across local magnetization sectors, with one even and one odd sublayer per circuit period. Averaging over circuit realizations distinguishes the annealed entropy \(-\log_2\mathbb E[F]\) from the quenched average \(\mathbb E[-\log_2F]\), where concavity of the logarithm ensures \(-\log_2\mathbb E[F]\le\mathbb E[-\log_2F]\).

\begin{figure}[tb]
\centering
\includegraphics{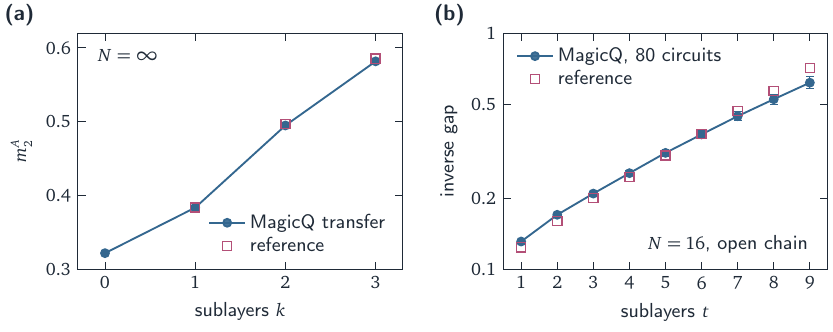}
\caption{Magic growth in charge-conserving circuits. (a)~Annealed entropy density on an infinite chain. Open symbols are from Fig.~1(e) of Ref.~\cite{xiao}. (b)~Inverse gap to saturation for 80 open 16-qubit circuits. Open symbols are from Fig.~2(a) of Ref.~\cite{xiao}.}
\label{fig:circuits}
\end{figure}

Consider an infinite chain of independent Haar-random qubits. A four-replica transfer operator gives the annealed density \(m_2^{A}\) through three sublayers with neither sampling nor truncation (Appendix~\ref{app:studiescircuits}). From \(m_2^A=\log_2(5/4)\) at \(k=0\), the density reaches \(0.383601\), \(0.494919\) and \(0.581795\) after \(k=1,2,3\) sublayers. At \(k=1\) the result differs from the point digitized from Fig.~1(e) of Ref.~\cite{xiao} by only \(2\times10^{-6}\) (Fig.~\ref{fig:circuits}(a)). At \(k=2\) and \(3\) the digitized values are higher by \(0.0020\) and \(0.0035\), respectively. Independent sampling on rings of \(N=8\) and \(10\) agrees with the calculation through \(k=2\).

On a finite chain we can build each charge-conserving gate directly in Python by assigning independent random phases to \(\ket{00}\) and \(\ket{11}\) and a \(2\times2\) Haar-random unitary to \(\mathrm{span}\{\ket{01},\ket{10}\}\), drawn via QR decomposition of a complex Gaussian matrix with sign-corrected diagonal entries in \(R\). The example evolves an eight-site N\'eel state through eight sublayers.
\par\noindent
\begin{minipage}{\linewidth}
\begin{lstlisting}[style=pysource]
import numpy as np
import magicq as mq

rng = np.random.default_rng(73)
psi = mq.State.basis(8, 0b01010101)
for t in range(8):
    for i in range(t % 2, 7, 2):
        a, b = rng.normal(size=(2, 2, 2))
        q, r = np.linalg.qr(a + 1j * b)
        phases = np.exp(2j * np.pi * rng.random(4))
        gate = np.diag(phases)
        gate[1:3, 1:3] = q * np.sign(r.diagonal().real)
        psi.apply(mq.Gate([i, i + 1], gate))
    print(t + 1, round(mq.moments(psi).sre2, 6))
\end{lstlisting}
\end{minipage}
\par
With seed~73, \(M_2\) reaches \(1.638481\) bits after one sublayer and \(4.712535\) bits after eight. It decreases between sublayers three and four. Figure~\ref{fig:circuits}(b) uses 16 sites and the correlated initial charges of Appendix~\ref{app:studiescircuits}.
Following Ref.~\cite{xiao}, we plot \(1/\Delta(t)\). We subtract \(M_2(t)\) from its mean at sublayers 64, 80 and 96 in each circuit, then average over 80 circuits to obtain \(\Delta(t)\). The sum includes the diagonal term and all 65\,535 nonzero XOR shifts. Open chains with time counted in sublayers give the smallest rms difference from the reference points (\(0.036\), Appendix~\ref{app:studiescircuits}).

\subsection{Mpemba relaxation}
\label{sec:li}

In a quantum Mpemba effect~\cite{ares2023,rylands2024,joshi2024,ares2025review,yu2025symmetry}, a state prepared further from equilibrium relaxes faster and overtakes one prepared closer to equilibrium. Such trajectory crossings occur both in \(U(1)\) symmetry restoration~\cite{liu2024mpemba,turkeshi2025mpemba,li} and in magic dynamics~\cite{xiao2026mpemba,aditya2025mpemba,li2026mpemba}, which we study separately below.

To track \(U(1)\) symmetry restoration in long-range charge-conserving random circuits~\cite{li}, let \(\rho_{A,Q}\) denote the reduced state \(\rho_A\) of subsystem \(A\) dephased across blocks of definite local charge \(Q_A\). The R\'enyi-2 entanglement asymmetry \(\Delta S_A=\ln[\Tr\rho_A^{2}/\Tr\rho_{A,Q}^{2}]\)~\cite{ares2023} vanishes if and only if \(\rho_A\) commutes with \(Q_A\). With \(P_A=\Tr\rho_A^{2}\) and \(C_A=P_A-\Tr\rho_{A,Q}^{2}\), Ref.~\cite{li} evaluates the annealed ratio \(\Delta S_A=\ln[\mathbb EP_A/(\mathbb EP_A-\mathbb EC_A)]\) for the first two spins of a 48-site open chain. Each layer contains \(N\) gates, with pairs drawn with weights proportional to \(|i-j|^{-\alpha}\). The initial states are tilted ferromagnets \(\prod_i\mathrm e^{-\mathrm i\theta Y_i/2}\ket{0\cdots0}\) at \(\theta/\pi\in\{0.2,0.3,0.4\}\). \par \MagicQ{} evolves the two-copy operators in the Heisenberg picture, averaging the gates analytically and truncating the bond dimension at \(\chi\) (Appendix~\ref{app:studiesasym}). For an \code{MPO}, use \code{prefix\_charge\_asymmetry} to evaluate all blocks starting at the left edge. A validation check at \(N=8\) and \(\alpha=1.5\) (seed~731) reproduces the exact initial values \(P_A=1\), \(C_A=0.300730\) and \(\Delta S_A=0.357718\) at \(\theta=0.2\pi\), and records a maximum discarded weight of \(0.0148\) by \(t=3\) at \(\chi=16\).
\begin{figure}[tb]
\centering
\includegraphics{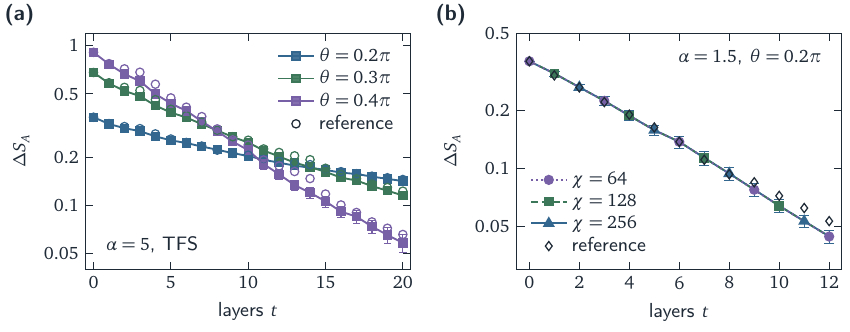}
\caption{Entanglement asymmetry of the first two spins in a 48-site chain. (a)~Three initial tilts at \(\alpha=5\). (b)~Three bond dimensions per sector at \(\alpha=1.5\) and \(\theta=0.2\pi\). Error bars are jackknife estimates. Open symbols are from Fig.~2 of Ref.~\cite{li}.}
\label{fig:asymmetry-study}
\end{figure}
Figure~\ref{fig:asymmetry-study} shows the results for eight circuit geometries. For \(\alpha=5\) and \(\chi=1200\), the tilt pairs \((0.2,0.3)\pi\), \((0.2,0.4)\pi\) and \((0.3,0.4)\pi\) cross after 15, 11 and 8 layers. Reference~\cite{li} gives 16, 11 and 9. For \(\alpha=1.5\), the unweighted calculation did not converge for \(\chi\le128\). Weighting the truncation by the initial state (Appendix~\ref{app:studiesasym}) gives \(\Delta S_A=0.0445(34)\) at \(t=12\) and \(\chi=256\). The digitized value is \(0.053\).

Reference~\cite{li2026mpemba} observed a magic Mpemba crossing in a disordered spin system on a digital quantum processor. The mechanism differs from that in Ref.~\cite{xiao2026mpemba}. Six spins prepared in \(\bigotimes_{j=0}^{5}R_y(\theta)\ket{0}\) at tilts \(\theta/\pi\in\{0.26,0.31,0.49\}\) evolve under the diagonal disordered Hamiltonian \(H=\sum_ih_iZ_i+\sum_{i<j}J_{ij}Z_iZ_j+\sum_{i<j<k}K_{ijk}Z_iZ_jZ_k\), with \(h_i\sim\mathrm{Uniform}(-15,15)\) and Gaussian couplings of standard deviation \(\mathrm e^{-(r_{\max}-r_{\min})/0.5}\).
\par\noindent
\begin{minipage}{\linewidth}
\begin{lstlisting}[style=pysource]
from itertools import combinations
import numpy as np
import magicq as mq

n, tilts = 6, [0.26, 0.31, 0.49]
rng = np.random.default_rng(731)
z = 1 - 2 * ((np.arange(2**n)[:, None] >> np.arange(n)) & 1)
init = []
for a in tilts:
    psi = mq.State.zero(n)
    c = mq.Circuit(n)
    for i in range(n):
        c.ry(i, float(np.pi * a))
    c.apply(psi)
    init.append(psi.amplitudes())
times = np.r_[0.0, np.logspace(-2, 5, 71)]
vals = np.empty((96, 3, len(times)))
for j in range(96):
    e = z @ rng.uniform(-15, 15, n)
    for order in (2, 3):
        for s in combinations(range(n), order):
            w = rng.normal() * np.exp(-(s[-1] - s[0]) / 0.5)
            e += w * np.prod(z[:, s], axis=1)
    ph = np.exp(-1j * np.outer(times, e))
    for k, psi0 in enumerate(init):
        vals[j, k] = [mq.moments(x).sre2 for x in ph * psi0]
late = vals[:, :, -5:].mean(axis=2)
gap = late[:, 2] - late[:, 0]
print("Initial:", np.round(vals[0, :, 0], 4).tolist(),
      "Late:", late.mean(0).round(4).tolist())
se = gap.std(ddof=1) / np.sqrt(len(gap))
print(f"Paired late gap: {gap.mean():.3f} +/- {se:.3f}")
\end{lstlisting}
\end{minipage}
\par
Because \(H\) is diagonal, each amplitude acquires only a phase. We compute \(M_2\) before averaging over disorder. In order of increasing tilt, the initial values are \(2.4789\), \(2.1078\) and \(0.0085\). The last five observations through \(t=10^{5}\) give means of \(3.2246\), \(3.6607\) and \(4.0329\), respectively. \par The state at \(\theta=0.49\pi\) starts with the least magic and ends with the most. Its late-time difference from the state at \(0.26\pi\) is \(0.808\pm0.003\) bits. Longer runs would be needed to determine whether this reversal persists.

\subsection{Magic spreading}
\label{sec:haar}

In brickwork circuits without conservation laws, Ref.~\cite{turkeshi2025spreading} predicts that the circuit depth needed for \(M_2\) to approach its global Haar value grows only logarithmically with chain length \(N\). Starting from \(\ket{0}^{\otimes N}\) on an open chain, odd layers apply independent Haar-random \(U(4)\) gates to pairs \((1,2),(3,4),\dots\) and even layers shift the pairs by one site to the right.

We first estimate the quenched entropy density \(-\mathbb{E}[\ln F]/N\) on eight qubits across 512 circuits of depth~20, using the QR construction of Section~\ref{sec:xiao} for each \(4\times4\) gate.
\par\noindent
\begin{minipage}{\linewidth}
\begin{lstlisting}[style=pysource]
import numpy as np
import magicq as mq

rng = np.random.default_rng(18)
n, depth = 8, 20
entropy = np.empty((512, depth))
for row in entropy:
    psi = mq.State.zero(n)
    for t in range(depth):
        for i in range(t % 2, n - 1, 2):
            a, b = rng.normal(size=(2, 4, 4))
            q, r = np.linalg.qr(a + 1j * b)
            u = q * np.sign(r.diagonal().real)
            psi.apply(mq.Gate([i, i + 1], u))
        row[t] = -np.log(mq.fourth_moment(psi)) / n
print(entropy.mean(axis=0)[[0, 9, 19]].round(5))
\end{lstlisting}
\end{minipage}
\par
\begin{figure}[!b]
\centering
\includegraphics[width=413.45468pt,height=149.55359pt]{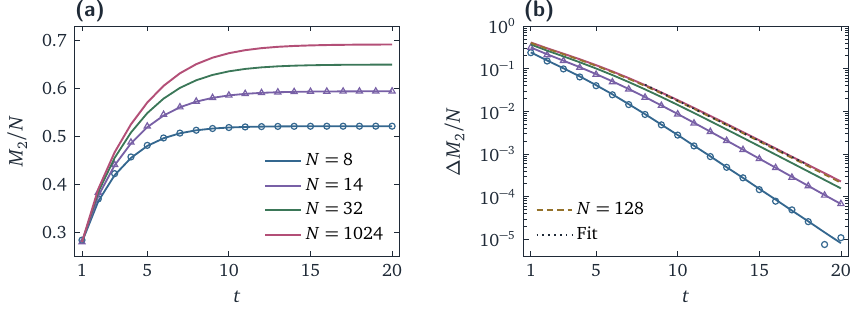}
\caption{Magic spreading in random circuits. (a)~Entropy density \(M_2/N\) with natural logarithms. (b)~Gap per site \(\Delta M_2/N\) to the annealed Haar value. Lines give annealed averages. Symbols give quenched averages over \(65\,536\) circuits at \(N=8\) and \(64\) at \(N=14\). The dotted line is the fit over layers 8--18.}
\label{fig:haar}
\end{figure}

At depths \(t=1,10,20\), the script gives \(0.28371\), \(0.51865\) and \(0.52143\). Figure~\ref{fig:haar} compares larger quenched ensembles at \(N=8\) and \(14\) against an annealed four-replica contraction of \(-\ln\mathbb{E}[F]/N\) extending to \(N=1024\). For the replica calculation, \MagicQ{} supplies the boundary states and Pauli operators contracted across 16 symmetry sectors with NumPy and SciPy (Appendix~\ref{app:studieshaar}). After the first layer, the mean fourth moment of each independent pair is \(4/7\). This gives an annealed entropy density of \(\tfrac12\ln(7/4)\) for every even \(N\).

In Fig.~\ref{fig:haar}(b), \(\Delta M_2=\ln[(2^N+3)/4]-M_2\) is the gap to the annealed Haar value. Fitting \(\ln(\Delta M_2/N)\) over layers 8--18 at \(N=128,256,512,1024\) gives a decay rate of \(0.43354\) per layer, consistent with \(0.43(3)\) in Ref.~\cite{turkeshi2025spreading}. If the gap per site decays as \(\exp(-\alpha t)\) with size-independent prefactor and rate, the depth required for a fixed total gap grows as \(\ln N\).

The fit uses the \href{https://github.com/MagicQ-Project/MagicQ/blob/872f05cb455eba8177660ef51ecea80a5731ca05/applications/haar_spreading.csv}{accompanying data table} and gives each point equal weight.
\par\noindent
\begin{minipage}{\linewidth}
\begin{lstlisting}[style=pysource]
import numpy as np

d = np.genfromtxt(
    "haar_spreading.csv", delimiter=",", names=True,
    usecols=("N", "t", "delta"),
)
m = (d["N"] >= 128) & (d["t"] >= 8) & (d["t"] <= 18)
y = np.log(d["delta"][m] / d["N"][m])
slope, _ = np.polyfit(d["t"][m], y, 1)
print(f"alpha = {-slope:.5f}")
\end{lstlisting}
\end{minipage}
\par

\subsection{Magic gradients}
\label{sec:gradients}

Run \verb|python -m pip install "magicq[torch]==0.7.0"| to install PyTorch~\cite{paszke2019pytorch}. The script uses \code{magicq.torch} to prepare \(\cos(\theta/2)\ket{00}+\sin(\theta/2)\ket{11}\) on the CPU, checks the derivative of \(M_2\) against a central difference and maximizes \(M_2\) by gradient ascent.
\par\noindent
\begin{minipage}{\linewidth}
\begin{lstlisting}[style=pysource]
import torch
from magicq import torch as mt

psi0 = torch.tensor([1, 0, 0, 0], dtype=torch.complex128)
cx = torch.eye(4, dtype=psi0.dtype)[[0, 3, 2, 1]]
def objective(theta):
    c, s = (theta / 2).cos(), (theta / 2).sin()
    ry = torch.stack([c, -s, s, c]).reshape(2, 2).to(psi0.dtype)
    return mt.sre2(mt.evolve(psi0, [(ry, 0), (cx, [0, 1])]))

theta = torch.tensor(0.13, dtype=torch.float64)
theta.requires_grad_()
h = 1e-5
(grad0,) = torch.autograd.grad(objective(theta), theta)
with torch.no_grad():
    fd = (objective(theta + h) - objective(theta - h)) / (2 * h)
for _ in range(18):
    (g,) = torch.autograd.grad(objective(theta), theta)
    with torch.no_grad():
        theta.add_(0.16 * g)
print(f"grad={grad0.item():.9f}, fd={fd.item():.9f}, "
      f"theta/pi={theta.item()/torch.pi:.6f}, "
      f"M2={objective(theta).item():.7f}")
\end{lstlisting}
\end{minipage}
\par
CNOT permutes Pauli strings up to signs, so \(M_2(\theta)=-\log_2[1-\sin^{2}(2\theta)/4]\). At \(\theta=0.13\), automatic differentiation gives \(0.364444833\) and the finite difference gives \(0.364444832\). At \(\theta=\pi/4\), the entropy reaches \(\log_2(4/3)\approx0.4150375\). The Bell state at \(\theta=\pi/2\) has zero magic. Starting at \(\theta=0\) gives zero gradient, so the optimizer stalls.

\begin{samepage}For tensor networks, \code{magicq.torch\_mps}, \code{torch\_sweeps} and \code{torch\_ctm} compute gradients of local witnesses~\cite{liao2019diff}. The derivative depends on the number of DMRG, TDVP or CTMRG sweeps performed. To reduce memory use, \code{checkpoint=True} recomputes intermediate results. Use a real, gauge-invariant objective. Check for level crossings, changes in the retained rank and sensitivity to the number of sweeps.\par\end{samepage}

\section{Performance}
\label{sec:performance}

The single-core measurements use \MagicQ{}~\mqlegacyversion{}. We tested the CPU optimizations and GPU routines in \MagicQ{}~\mqversion{} on an Apple M4 and an NVIDIA L4, respectively.

\begin{figure}[!htb]
\centering
\includegraphics[width=.91\textwidth]{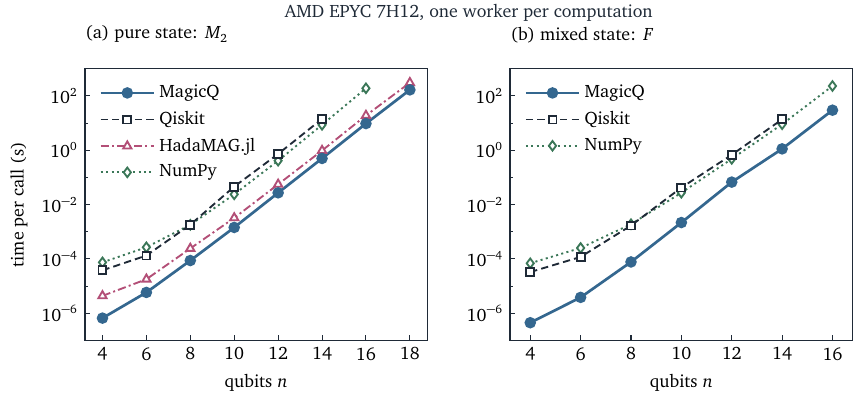}
\caption{Single-core runtimes on an AMD EPYC 7H12 for (a)~pure-state \(M_2\) and (b)~mixed-state \(F\). Points and bars show the median and range of three runs. Each curve ends at its largest measured size.}\label{fig:perfcomparison}
\end{figure}

Figure~\ref{fig:perfcomparison} and Table~\ref{tab:perfcomparison} compare runtimes on one core of an AMD EPYC 7H12 for pure-state \(M_2\) and mixed-state \(F\). At \(n=18\), evaluating pure-state \(M_2\) took 168~s in \MagicQ{} versus 307~s in HadaMAG.jl~\cite{hadamag}. At \(n=16\), evaluating mixed-state \(F\) took 30.0~s in \MagicQ{} versus 233~s in the fastest tested NumPy~\cite{numpy2020} implementation.

\begin{table}[!htb]
\centering
\caption{Median single-core runtimes (seconds) at selected qubit counts from Fig.~\ref{fig:perfcomparison}. Dashes denote untested sizes (Appendix~\ref{sec:protocol}).}
\label{tab:perfcomparison}
\begin{tabular}{@{}lrrrr@{}}
\toprule
 & \multicolumn{2}{c}{Pure state, \(M_2\)} & \multicolumn{2}{c}{Mixed state, \(F\)}\\
\cmidrule(lr){2-3}\cmidrule(l){4-5}
Software & \(n=14\) & \(n=18\) & \(n=14\) & \(n=16\)\\
\midrule
\textbf{\MagicQ{} (\mqlegacyversion{})} & \textbf{0.502} & \textbf{168} & \textbf{1.13} & \textbf{30.0}\\
Qiskit 2.3.0 & 14.3 & --- & 13.8 & ---\\
HadaMAG.jl 0.1.0 & 0.979 & 307 & --- & ---\\
NumPy 2.2.6 (fastest tested) & 8.68 & --- & 9.11 & 233\\
\bottomrule
\end{tabular}
\end{table}

Each program received the same double-precision input, either \(\ket a\) or \(0.37\ket a\bra a+0.63\ket b\bra b\). Results agreed within \(1.3\times10^{-14}\) in relative terms. HadaMAG.jl uses an XOR transform~\cite{hadamag} and Qiskit~\cite{qiskit2024} computes a full Pauli expansion~\cite{hantzko2024}. For NumPy we used the faster of a tensorized decomposition and a vectorized paired transform.

\subsection{CPU kernel performance}
\label{sec:perfdense}

Evaluating \(4^{n}\) Pauli strings one by one on a dense state vector costs \(O(8^n)\) operations, whereas transforming each XOR bit-flip family together lowers the cost to \(O(n4^n)\). Table~\ref{tab:ablation} shows the effect of storing or discarding the Pauli coefficients and of using the paired kernel with one or four CPU threads.

\begin{table}[!htb]
\centering
\caption{Median runtime (milliseconds) to evaluate pure-state \(F\) on an Apple M4 with \MagicQ{}~\mqversion{} over nine timed calls after one warm-up. For each \(n\), all methods use the same pure state. Dashes denote unmeasured sizes.}
\label{tab:ablation}
\begin{tabular}{@{}lrrrr@{}}
\toprule
Method & \(n=8\) & \(n=10\) & \(n=12\) & \(n=14\)\\
\midrule
Individual Pauli strings & 16.84 & 1084 & --- & ---\\
Stored Pauli spectrum & 0.215 & 3.86 & 67.08 & ---\\
Streamed Pauli rows & 0.216 & 3.73 & 63.82 & 1358\\
Paired \code{fourth\_moment}, 1 worker & 0.0300 & 0.537 & 9.72 & 186.7\\
Paired \code{fourth\_moment}, 4 workers & 0.0320 & 0.224 & 4.02 & 60.71\\
\bottomrule
\end{tabular}
\end{table}

The results for \(F\) agree within \(7\times10^{-18}\) at each size. At \(n=12\), summing the fourth powers as each row arrives from \code{pauli\_blocks} reduces peak resident memory from \(133.59\) to \(5.56\)~MiB. The \(4^{12}\) coefficients alone occupy \(128\)~MiB in double precision.

If only \(F\) is required, \code{fourth\_moment} avoids forming signed rows. It combines Hermitian pairing, higher-radix butterflies and direct reduction. At \(n=14\), requesting four workers reduces the median from \(186.7\) to \(60.71\)~ms. At \(n=8\) there is no benefit. The automatic setting \code{threads=0} keeps such small calculations on one worker.

To isolate the effect of pairing (Appendix~\ref{app:paired}), we used identical radix-two butterflies on a single thread and summed the fourth powers immediately. At \(n=12\), pairing reduced the median time from \(50.26\) to \(27.67\)~ms for a pure state and from \(82.62\) to \(50.79\)~ms for a rank-two mixture.

\subsection{GPU performance}
\label{sec:perfgpu}

\begin{figure}[!htb]
\centering
\includegraphics[width=417.06885pt,height=145.23386pt]{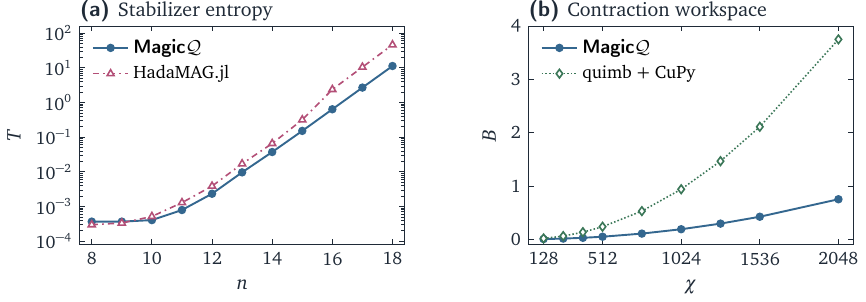}
\caption{GPU benchmarks on an NVIDIA L4. (a)~Median time \(T\) in seconds to compute \(M_2\) for a pure state of \(n\) qubits. (b)~Peak additional CuPy allocation \(B\) in GiB for a complex two-site contraction at bond dimension \(\chi\). The inputs are already on the device and excluded from \(B\).}
\label{fig:gpu}
\end{figure}

Both comparisons in Fig.~\ref{fig:gpu} use double precision on one NVIDIA L4. Within each comparison, the two implementations receive identical inputs.

\paragraph{Stabilizer entropy.}
Figure~\ref{fig:gpu}(a) compares \code{magicq.gpu.sre2} with HadaMAG.jl~\cite{hadamag}. Each call starts with a normalized complex Gaussian vector on the host and returns \(M_2\) to the host. The timings include transfer and synchronization but exclude compilation and tuning. HadaMAG.jl takes less time at \(n=8,9\). At \(n=18\), the median times are \(11.27\)~s for \MagicQ{} and \(46.08\)~s for HadaMAG.jl. The results agree to within \(2\times10^{-15}\) bits on all eleven inputs.

\paragraph{Contraction workspace.}
In Fig.~\ref{fig:gpu}(b), the two-site effective Hamiltonian has five operator channels. \MagicQ{} sums their contributions one at a time. The contraction path used with \code{array\_contract} in quimb~\cite{gray2018quimb} with CuPy retains the channel index until the last step. At \(\chi=2048\), the peak workspace for this contraction is \(0.75\)~GiB in \MagicQ{} and \(3.75\)~GiB in quimb with CuPy (Appendix~\ref{sec:protocol}).

\subsection{Representation costs}
\label{sec:perfcost}
\label{sec:perfmps}

In complex double precision, a state vector needs \(16\cdot2^n\) bytes. A density matrix needs \(16\cdot4^n\) bytes, reaching 16~GiB at \(n=15\) before workspace allocation. At fixed bond dimension \(\chi\), sampling one Pauli string from a pure MPS costs \(O(N\chi^3)\). For an MPDO of bond dimension \(D\), exact four-copy contraction needs \(O(ND^5)\) operations and \(O(D^4)\) memory. With \(D=\chi^2\), even \(\chi=10\) requires \(1.49\)~GiB for one complex four-copy buffer.

\subsection{Local timing}
\label{sec:perftiming}

To measure the effect of threading on your CPU, prepare a 12-qubit state before starting the timer. For each thread count, the example discards one warm-up call and reports the median time of seven calls to \code{fourth\_moment}.
\par\noindent
\begin{minipage}{\linewidth}
\begin{lstlisting}[style=pysource]
import statistics
import time
import magicq as mq

psi = mq.State.plus(12)
mq.Circuit(12).t(0).apply(psi)
for w in (1, 4):
    f = mq.fourth_moment(psi, threads=w)  # warm-up
    ms = []
    for _ in range(7):
        t0 = time.perf_counter()
        f = mq.fourth_moment(psi, threads=w)
        ms.append(1e3 * (time.perf_counter() - t0))
    print(f"w={w}: {statistics.median(ms):.4f} ms, F={f:.12f}")
\end{lstlisting}
\end{minipage}
\par
Only qubit~0 receives a \(T\) gate, so both calls should give \(F=3/4\) up to rounding. If a call takes less than a millisecond, time several calls together. When comparing MPS sampling methods, measure how long each takes to reach the same standard error.

\begin{samepage}For CUDA~12, run \verb|python -m pip install "magicq[cuda12]==0.7.0"|. For CUDA~13, replace \code{cuda12} with \code{cuda13}. The example selects the CPU if CuPy finds no CUDA device.\par\nopagebreak
\noindent
\begin{minipage}{\linewidth}
\begin{lstlisting}[style=pysource]
import magicq as mq

psi = mq.State.plus(12)
mq.Circuit(12).t(0).apply(psi)
info = mq.diagnostics()["cupy"]
cuda = info.get("backend") == "cuda" and info.get("devices")
device = "cuda" if cuda else "cpu"
m = mq.measure(psi, device=device)
print(device, round(float(m.sre2), 6))
\end{lstlisting}
\end{minipage}
\par
\end{samepage}Both backends give \(M_2=0.415037\). To time a GPU calculation, synchronize the stream before starting the clock and again before stopping it. Figure~\ref{fig:gpu}(a) uses the specialized scalar routine, which skips the weight histograms.

\section{Conclusion}
\label{sec:conclusion}

\MagicQ{} lets users compute quantum magic in pure and mixed states from Python on a standard CPU. The C++17 core evaluates Pauli moments from dense states using a paired XOR-FWHT. Only one family of Pauli strings needs to be processed at a time. Tensor networks extend these calculations to spin chains and provide local density matrices for two-dimensional lattices. CuPy supplies optional GPU acceleration, and PyTorch supports automatic differentiation.

The noisy chain in Section~\ref{sec:mpo} illustrates why the choice of diagnostic matters. Its global witness is negative and every pair of spins is a stabilizer mixture. Reversing the encoding recovers a single qubit whose robustness exceeds one. For mixed states of up to three qubits, \code{robustness} can settle such inconclusive witness tests directly.

For a small chain, compare the tensor-network result with a dense calculation. For longer chains, vary the bond dimension, sweep count and time step independently. Sampling intervals quantify statistical uncertainty for the stored tensors. They do not account for truncation or incomplete convergence. Gradients likewise refer to the finite sequence of sweeps used in the calculation. \par The GPU benchmarks cover a single device. The distributed XOR calculation was checked across two hosts for numerical agreement only. Single-host multi-GPU scaling and ROCm execution remain unverified. Metal support covers selected single-precision PyTorch operations.

\MagicQ{} does not yet evolve states under non-Hermitian Hamiltonians. Supporting postselected non-Hermitian dynamics would require applying a trace-nonincreasing Kraus operator \(K\), such as a suitably rescaled \(\mathrm e^{-\mathrm iH_{\mathrm{eff}}t}\), and returning the normalized state \(\rho'=K\rho K^{\dagger}/p\) together with its survival probability \(p=\Tr(K\rho K^{\dagger})\). For \(p>0\), \(\rho'\) is a valid density matrix and can be analyzed with the existing diagnostics. A biorthogonal operator formed from left and right eigenvectors need not be a physical state. Biorthogonal entanglement entropies in non-Hermitian free fermions can be negative or dip sharply at exceptional crossings. Electrical circuits can emulate these effects~\cite{lee2022ebs,chlNHZou2024EBS,chlNHZou2025Negative,chlNHLiu2025Dip,chlNHXue2026Negative}.

One application would be to test whether boundary accumulation in the non-Hermitian skin effect, together with its non-Bloch band description and skin-topological modes~\cite{chlNHLee2019Anatomy,chlNHLee2019Hybrid,chlNHHelbig2020BBC,chlNHJiang2023Transmutation}, limits the spread of magic. Other questions concern the size dependence of magic near non-Hermitian critical points and the critical skin effect~\cite{chlNHLi2020Critical,chlNHArouca2020Scaling}, and how magic responds to exceptional points and parity-time symmetry breaking~\cite{chlNHStegmaier2021Defect,chlNHMeng2024Review,chlNHLei2024Activating,chlNHYang2024Percolation}. Possible examples include interacting models with emergent Fermi surfaces, skin clusters and Fock-space skin effects~\cite{chlNHMu2020Fermi,chlNHLee2021ManyBody,chlNHShen2022Clusters,chlNHQin2023Polarons,chlNHShen2024Scars,chlNHYang2025Clustering,chlNHHao2026Markov,chlNHLiu2026Drag}, as well as models governed by anyonic statistics or many-body criticality~\cite{chlNHQin2025Anyonic,chlNHQin2026Critical,chlNHQin2026Anyon}.

Theoretical proposals include dissipative cold-atom lattices and Rydberg arrays~\cite{chlNHLi2020Switch,chlNHShen2023YangLee,chlNHQin2024Kinked}, while digital quantum processors have already realized the skin effect, interacting bursts, knotted non-Hermitian bands and feedback-directed monitored circuits~\cite{shen2025skin,koh2026bursts,chlNHNg2026Knotted,chlNHShen2026Feedback}. Postselection reduces the number of retained runs, and hardware noise can leave the retained state mixed. In this setting, a positive witness could certify magic even when the full robustness calculation is impractical.

\section*{Acknowledgements}
The authors thank the developers of Eigen, whose headers are bundled with the library, and of the
packages used as baselines.
The authors acknowledge the assistance of Opus 5.5, 6.2 Astra, Gemini 4 Carbon and Codex in software development and manuscript preparation.

\paragraph{Funding information}
J.-X.Z. acknowledges support
from the National Natural Science Foundation of China (grants 12374046 and 11874316) and the
Shanghai Science and Technology Innovation Action Plan (grant 24LZ1400800). J.-X.Z. also
acknowledges support from the National Basic Research Program of China (grant 2015CB921103) and the
Program for Changjiang Scholars and Innovative Research Teams in Universities (grant IRT13093).
C.H.L. acknowledges support from the Singapore Ministry of Education Academic Research Fund
Tier~2 under award \mbox{MOE-T2EP50224-0007}.
S.L. was supported by the Gordon and Betty Moore Foundation (grant GBMF8685) towards the Princeton theory program, the Gordon and Betty Moore Foundation's EPiQS Initiative (grant GBMF11070), the Global Collaborative Network Grant at Princeton University, the Simons Investigator Grant No. 404513, the NSF MRSEC (grant DMR-2011750), the Simons Collaboration on New Frontiers in Superconductivity (grant SFI-MPS-NFS-00006741-01), the Princeton Catalysis Initiative (PCI), and the Schmidt Transformative Technology Fund at Princeton University.
H.-Z.L. acknowledges a scholarship from the China Scholarship Council (No.~202506890103).

\paragraph{Software and data availability}
The MIT-licensed \href{\mqtag}{\MagicQ{}~\mqversion{}} release includes the Python and C++ interfaces, tests and \href{https://github.com/MagicQ-Project/MagicQ/tree/v0.7.0/benchmarks}{benchmark programs}. The \href{https://github.com/MagicQ-Project/MagicQ/tree/872f05cb455eba8177660ef51ecea80a5731ca05/applications}{Haar circuit example} was added after this release. The \href{\mqlegacytag}{earlier release} and \href{https://arxiv.org/abs/2612.20433v1}{original ancillary material} document the spin-chain and circuit calculations and the single-core comparison. The numerical supplement contains executable Python examples, CPU measurements and the data and scripts for Figs.~\ref{fig:haar} and~\ref{fig:gpu}.

\begin{appendix}
\numberwithin{equation}{section}

\section{Core algorithms and estimators}
\label{app:dense}
\label{app:networks}
This appendix derives the Hermiticity-paired transform in Algorithm~\ref{alg:paired} and the statistical error bars used in Section~\ref{sec:networks}. Additional implementation details appear in the \href{\mqnotes}{technical notes}.

\subsection{Paired half blocks}
\label{app:fwht}
\label{app:paired}
Write each computational-basis index in binary as \(b=\sum_jb_j2^{j}\). Two \(n\)-bit masks \(x\) and \(z\) define the Hermitian Pauli string~\cite{gottesman1997} \(P(x,z)=\mathrm i^{|x\wedge z|}X^{x}Z^{z}\), where \(|\cdot|\) counts set bits so that \(x_j=z_j=1\) places \(Y=\mathrm iXZ\) on qubit~\(j\). Substituting \(Z^{z}\ket b=(-1)^{b\cdot z}\ket b\) and \(X^{x}\ket b=\ket{b\oplus x}\) into \(r_{x,z}=\Tr[\rho\,P(x,z)]\) gives
\begin{equation}
\begin{aligned}
\widehat D_x(z)&=\sum_b(-1)^{b\cdot z}D_x(b),\\
r_{x,z}&=\mathrm i^{|x\wedge z|}\,\widehat D_x(z),
\end{aligned}
\label{eq:pauliconv}
\end{equation}
matching Eq.~\eqref{eq:xorfwht}. The in-place fast Walsh--Hadamard transform~\cite{shanks1969,fino1976} evaluates \(\widehat D_x\) in \(n\) stages, where stage~\(k\) replaces \(f(b)\) and \(f(b+2^{k})\) by their sum and difference for every \(b\) with \(b_k=0\).

For the diagonal family \(x=0\), the real populations \(D_0(b)=\rho_{bb}\) transform at full length \(d=2^{n}\) to yield \(r_{0,z}=\widehat D_0(z)\), including \(r_{0,0}=1\). For \(x\neq0\), let \(q\), \(K=\{b:b_q=0\}\), \(b'\) and \(z'\) be defined as in Section~\ref{sec:paired}. Because \(x_q=1\), the map \(b\mapsto b\oplus x\) bijects \(K\) onto its complement, and \((-1)^{(b\oplus x)\cdot z}=(-1)^{b\cdot z+|x\wedge z|}\). Applying Eq.~\eqref{eq:hermitian} folds the sum onto \(K\),
\begin{equation*}
\widehat D_x(z)=\sum_{b\in K}(-1)^{b\cdot z}\bigl[D_x(b)+(-1)^{|x\wedge z|}\,\overline{D_x(b)}\bigr],
\end{equation*}
where \(b\cdot z=b'\cdot z'\) is independent of \(z_q\) (since \(b_q=0\) on \(K\)), and the bracket equals \(2\operatorname{Re}D_x(b)\) for even \(|x\wedge z|\) and \(2\mathrm i\operatorname{Im}D_x(b)\) for odd \(|x\wedge z|\). Restoring the phase \(\mathrm i^{|x\wedge z|}\) and writing the sum in terms of \(h_x(z')\) from Eq.~\eqref{eq:half} gives
\begin{align}
r_{x,z}&=(-1)^{|x\wedge z|/2}\,2\operatorname{Re}h_x(z')\quad\text{for even }|x\wedge z|,\label{eq:reven}\\
r_{x,z}&=-(-1)^{(|x\wedge z|-1)/2}\,2\operatorname{Im}h_x(z')\quad\text{for odd }|x\wedge z|.\label{eq:rodd}
\end{align}
The two masks sharing a given \(z'\) differ only in \(z_q\) and hence have opposite parity of \(|x\wedge z|\), so each complex entry \(h_x(z')\) yields one even-parity and one odd-parity string with coefficients \(\pm a_{z'}\) and \(\pm c_{z'}\) as in Algorithm~\ref{alg:paired}. Summing squares and fourth powers across \(z\) gives
\begin{align}
\sum_zr_{x,z}^{2}&=4\sum_{z'}|h_x(z')|^{2},\notag\\
S_x&=16\sum_{z'}\bigl[(\operatorname{Re}h_x(z'))^{4}+(\operatorname{Im}h_x(z'))^{4}\bigr],
\label{eq:fourth16}
\end{align}
whereas \(x=0\) contributes \(\sum_z\widehat D_0(z)^{2}\) and \(S_0=\sum_z\widehat D_0(z)^{4}\) directly. Dividing the sums over all families by \(d\) recovers \(U\) and \(F\) in Eqs.~\eqref{eq:purity} and~\eqref{eq:fourth}. Each nonzero family uses one complex transform of length \(d/2\), performing \((n-1)d/4\) complex butterflies instead of \(nd/2\) for a full-length complex row, a ratio \((n-1)/(2n)\). Total arithmetic across all families scales as \(O(n4^{n})\), and each worker needs a transform buffer of \(d/2\) complex numbers in addition to the input.

\subsection{Sampled estimators}
\label{app:tnsampling}
\paragraph{Pure states.}
For an \(N\)-site pure state, \(\Xi_P=r_P^{2}/d\) defines a probability distribution over Pauli strings (\(\sum_P\Xi_P=U=1\)), and \(F=\sum_P\Xi_Pr_P^{2}\). Sequential contraction of an MPS with bond dimension \(\chi\) draws exact independent samples from \(\Xi\) in \(O(N\chi^{3})\) operations per string~\cite{ferris2012,sampling}. Because the identity string has known probability \(a=2^{-N}\) and \(r_I^{2}=1\), \code{sample\_sre2} draws \(K\) strings conditioned on \(P\neq I\). From the sample mean \(\hat\mu\) and sample standard deviation \(s\) of \(Y=r_P^{2}\in[0,1]\) (whose exact conditional mean is \(\mu\)), it returns \(\widehat F=a+(1-a)\,\hat\mu\) and \(\widehat M_2=-\log_2\widehat F\). Because \(F=a+(1-a)\mu\), the estimator \(\widehat F\) is unbiased, whereas convexity of \(-\log_2\) gives \(\widehat M_2\) a nonnegative Jensen bias \(\mathbb E\widehat M_2\ge M_2\) of order \(1/K\). First-order propagation of \(s/\sqrt K\) yields the standard error \((1-a)\,s/(\sqrt K\,\widehat F\ln2)\). By Hoeffding's inequality~\cite{hoeffding1963} on \([0,1]\), \(|\hat\mu-\mu|<\epsilon=\sqrt{\ln40/(2K)}\) holds with probability at least \(0.95\). Clamping \(\mu_\pm=\min(1,\max(0,\hat\mu\pm\epsilon))\) and setting \(F_\pm=a+(1-a)\mu_\pm\) produces the distribution-free 95\% interval \([-\log_2F_{+},-\log_2F_{-}]\), which is bounded above by \(N\) because \(F_{-}\ge a\). Deterministic four-copy contraction~\cite{haug2023mps} on an MPO of bond dimension \(D\) instead costs \(O(ND^{5})\) time and \(O(D^{4})\) memory, with \(D\le\chi^{2}\) for a pure MPS.

\paragraph{Mixed blocks.}
For a left block \(A\) of \(\ell\) sites (\(d=2^{\ell}\)) in an \code{MPO} of bond dimension \(D\), \code{sample\_witness2} traces out the complement and brings the Pauli MPS~\cite{tarabunga2024pauli} of \(c_P=\Tr(\rho_AP)\) into canonical form in \(O(\ell D^{3})\) operations, obtaining \(Z=\sum_Pc_P^{2}=dU\) exactly. It then draws \(K\) strings (identity included) with probability \(c_P^{2}/Z\) at \(O(\ell D^{2})\) cost per string, so that \(\mathbb E[c_P^{2}]=\sum_Pc_P^{4}/Z=F/U\). Because \(c_I^{2}=1\) ensures \(1/Z\le F/U\le1\), Eq.~\eqref{eq:w2} takes the form \(\mathcal W_2=2\log_2U-\log_2\mathbb E[c_P^{2}]=w(F/U)\) with \(w(y)=2\log_2U-\log_2y\). From the unbiased sample mean \(\hat\mu\) of \(c_P^{2}\) and its sample standard deviation \(s\), the routine returns the clamped estimate \(w(\min(1,\max(1/Z,\hat\mu)))\), standard error \(s/(\sqrt K\,\hat\mu\ln2)\), and 95\% Hoeffding interval \([w(y_{+}),w(y_{-})]\) with \(y_\pm=\min(1,\max(1/Z,\hat\mu\pm\epsilon))\). Because \(F/U\in[1/Z,1]\), the event \(|\hat\mu-F/U|<\epsilon\) of probability at least \(0.95\) places \(\mathcal W_2\) inside this finite interval. Whenever the lower endpoint \(w(y_{+})\) is positive and the stored operator is a valid density matrix, block \(A\) is certified to have magic at 95\% confidence.

\paragraph{Scope of the uncertainties.}
Exact contractions and sampling intervals refer to the stored tensors. The density operator they represent must be Hermitian and positive semidefinite with unit trace. Neither standard errors nor Hoeffding bounds include systematic errors from singular-value truncation to rank \(\chi\)~\cite{vidal2003,vidal2004}, second-order Trotter--Suzuki splitting~\cite{trotter1959,suzuki1976}, incomplete DMRG or CTMRG iterations, or positivity violations in approximate environments, all of which must be checked separately as discussed in Section~\ref{sec:networks}.

\section{Numerical validation and benchmark settings}
\label{app:studies}
\label{app:performance}
For reference curves available only as vector graphics, we extracted the marker centers or polyline vertices. Statistical error bars exclude digitization uncertainty. Exact software releases and archives are listed in the availability statement.

\subsection{Ising ring}
\label{app:studiesising}
Under the free-fermion mapping of the even-parity Ising ring~\cite{lieb1961,pfeuty1970}, each Pauli string factors into Majorana operators indexed by site subsets \(A\) and \(B\), and Wick's theorem gives \(\langle P_{A,B}\rangle^{2}=\det(G_{A,B})^{2}\) from the real orthogonal ground-state covariance matrix \(G\). By the Cauchy--Binet formula, \(\Xi\) separates into a uniform subset \(A\) and, conditioned on \(A\), a projection determinantal point process with kernel \(G_A^{\mathsf T}G_A\). \MagicQ{} draws \(B\) exactly via the sequential algorithm of Ref.~\cite{hough2006}, whose pivot weights multiply directly to the unbiased score \(\det(G_{A,B})^{2}\). Figure~\ref{fig:ising} uses \(N=20\) and \(10^{6}\) draws at each of the 27 field values, matching the digitized curve to \(9.5\times10^{-5}\)~rms (at most \(2.1\times10^{-4}\)), comparable to the sampling standard errors of \(1.6\times10^{-5}\) to \(1.4\times10^{-4}\). At \(N=14\), sampled values agree with dense enumeration to \(7.6\times10^{-5}\)~rms, and Kramers--Wannier duality \(F(1/h)=F(h)\) holds to \(2\times10^{-12}\) under dense evaluation and within statistical error under sampling.

\subsection{Charge-conserving circuits}
\label{app:studiescircuits}
For the first three sublayers of the infinite chain we average \(F=\Tr[\rho^{\otimes4}\Lambda^{\otimes N}]\) over Haar-random single-qubit product states and charge-conserving gates exactly. Averaging one Haar qubit projects onto the symmetric four-copy subspace divided by~5, and averaging a charge-conserving two-qubit gate projects onto charge-resolved four-copy permutations spanning 70 local basis elements. Sublayers \(k=0\) and \(1\) reduce to direct scalar contractions, while at \(k=2\) and \(3\) the annealed density \(m_2^{A}\) follows from the leading eigenvalue of a transfer operator of dimension \(70\) or \(4900\), converged to relative residual \(10^{-12}\) by matrix-free power iteration. Here \(m_2^{A}\) equals \(-\tfrac12\log_2\) of the two-site eigenvalue (and \(-\log_2\) of the one-site value at \(k=0\)). Because the transfer dimension grows 70-fold per sublayer, exact evaluation stops at \(k=3\), matching the first digitized marker to \(2\times10^{-6}\) and agreeing within one standard error with sampled 8- and 10-site rings (\(2\times10^{5}\) and \(10^{5}\) circuits) for \(k\le2\).

The finite-chain trajectories in Fig.~\ref{fig:circuits}(b) initialize site~\(j\) in \(\sqrt{(1+z_j)/2}\,\ket0+\sqrt{(1-z_j)/2}\,\ket1\) with \(z_j=\min(1,\max(-1,2\eta_j))\), drawn from a zero-mean Gaussian random field with covariance \(\langle\eta_i\eta_j\rangle=0.04\,\mathrm e^{-(i-j)^{2}/32}\). We compute \(F\) by summing the diagonal contribution and all nonzero XOR shifts for each circuit. For each trajectory, we subtract \(M_2(t)\) from the mean of \(M_2\) at sublayers 64, 80 and 96. We average this difference over trajectories to obtain \(\Delta(t)\) and report its reciprocal where the mean exceeds two standard errors. Comparing 80-circuit averages under three boundary and time-unit conventions against the nine digitized points yields rms differences of \(0.036\) for open chains in sublayers (plotted), versus \(0.32\) for periodic rings in sublayers and \(6.8\) for periodic rings in two-sublayer periods. Extending \(N=16\) runs to 192 sublayers shows local log-log slopes drifting between \(-0.4\) and \(-3\), so no power-law exponent is fitted.

\subsection{Entanglement asymmetry}
\label{app:studiesasym}
Because \(P_A\) and \(C_A\) are two-copy expectations \(\Tr[(\rho\otimes\rho)O]\), \MagicQ{} evolves the boundary operators \(O_P\) and \(O_C\) in the Heisenberg picture following Appendix~A of Ref.~\cite{li} and Ref.~\cite{turkeshi2025mpemba}. Averaging a two-qubit gate over two copies gives a rank-16 projector acting on six two-copy states per site, producing physical-dimension-6 operator trains updated via swap networks and SVD truncation at bond cap \(\chi\) and relative threshold \(\epsilon\). For each geometry, the same evolved operators give the result at all initial tilts. We estimate delete-one jackknife errors~\cite{quenouille1956,tukey1958,efron1981} across eight independent geometries. Drawing gate pairs with replacement according to \(|i-j|^{-\alpha}\) matches a 20\,000-circuit dense six-site simulation within \(0.4\) to \(1.7\) standard errors. At \(\alpha=5\) (Fig.~\ref{fig:asymmetry-study}(a)), the results at \(\chi=48\) and \(\chi=1200\) agree to \(1.4\times10^{-4}\)~rms, with a maximum discarded weight fraction of \(1.4\times10^{-9}\) at \(\chi=1200\).

At \(\alpha=1.5\) (Fig.~\ref{fig:asymmetry-study}(b)), unweighted operator trains fail to converge by \(\chi=128\). The plotted curves instead truncate in the initial-state-weighted norm \(D^{\otimes N}O\) with \(D=\operatorname{diag}(\sqrt{w})\), \(w=(u^{2},uv,uv,uv,uv,v^{2})\) and \(u=\cos^{2}(\theta/2)\), block-diagonalized across conserved first-copy ket-minus-bra charge sectors \(Q\) (giving \(P_A=P_0+2P_1+2P_2\) and \(C_A=2(P_1+P_2)\)). At \(\epsilon=10^{-14}\), increments from \(\chi=64\) to \(128\) and from \(128\) to \(256\) stay below \(8.6\times10^{-5}\) and \(3.1\times10^{-5}\), meeting \(\max(10^{-4},0.01\,(\Delta S_A)_{\chi=256})\) and matching a time-reversed gate-order check at \(t=6\) and \(12\). The jackknife bars at \(\chi=256\) exclude residual truncation bias beyond this empirical check at \(\theta=0.2\pi\).

\subsection{Haar-random circuits}
\label{app:studieshaar}
The four-copy Haar average for a two-qubit \(U(4)\) gate projects onto the span of the 24 permutation operators~\cite{collins2006,turkeshi2025spreading}. On each qubit only the Young diagrams \((4)\), \((3,1)\) and \((2,2)\) survive, giving a local operator space of dimension \(1^2+3^2+2^2=14\), while left and right actions of the Klein four-group partition virtual bonds into 16 symmetry sectors. Contractions are exact at \(N=8\) and \(10\), and truncate to a nominal rank of 300 on larger chains (reaching up to 305 when nearly degenerate singular values are kept together). Quenched runs draw gates via sign-fixed QR factorization of complex Gaussian matrices from a deterministic stream keyed by base seed \(240703929\), chain size \(N\) and circuit index (starting at index~0 for \(N=8\) and index~1024 for \(N=14\)).

\subsection{Benchmark settings}
\label{sec:protocol}
For the double-precision measurements in Fig.~\ref{fig:perfcomparison} and Table~\ref{tab:perfcomparison}, we pinned each process to a single AMD EPYC 7H12 core and used one thread. \MagicQ{} was built from commit \href{https://github.com/MagicQ-Project/MagicQ/commit/577a770b39f9cd2845a39f413581572159d43464}{\code{577a770}} (matching the release~\mqlegacyversion{} library sources) using GCC~13.2.0 in \code{Release} mode without fast-math or host-specific flags, and compared against Qiskit~2.3.0, NumPy~2.2.6 and HadaMAG.jl~0.1.0 on Julia~1.12.4 (serial CPU second-order entropy). File I/O, module imports, JIT compilation and at least one full warm-up call completed prior to timing. Each plotted value reports the median across three independent process launches, with bars spanning minimum to maximum. Within each launch, sizes \(n\le12\) ran in randomized order using the median of seven batched timings (up to 256 calls per batch, running Julia garbage collection between inputs), whereas sizes \(n\ge14\) timed one complete call per launch. Additional comparisons with Qiskit Aer~\cite{qiskitaer} appear in the \href{\mqnotes}{technical notes}.

For the Apple M4 tests we compiled the C++ code using Apple clang~17 with \code{-O3 -DNDEBUG -std=c++17} on macOS~26.3 (arm64). Each entry of Table~\ref{tab:ablation} uses a fresh process. We prepare the normalized complex double-precision input before timing and record peak resident memory with \code{getrusage}. For the controlled radix-two test we alternate execution order over ten measured calls per algorithm after warming up both paths. The mixed state combines two independently generated pure states with weights 0.7 and 0.3.

The measurements in Fig.~\ref{fig:gpu} use \MagicQ{}~\mqversion{}, Python~3.13.18, NumPy~2.4.6, CuPy~14.0.1 and CUDA~13. In panel~(a), both entropy implementations use the same \code{complex128} input for each \(n\), drawn with NumPy seed \(299+n\). HadaMAG.jl~0.1.0 uses Julia~1.12.6 and CUDA.jl~6.4.1. We discard the first call for each size. Up to 16 qubits, we choose the HadaMAG batch size and thread count with the shortest median in three separate trials per setting over the pairs \((128,128)\), \((128,256)\), \((512,256)\) and \((1024,256)\). At 17 and 18 qubits we fix \((1024,256)\) in advance. We timed each package ten times per size through 16 qubits and three times at 18. At 17 qubits we timed ten calls for \MagicQ{} and three for HadaMAG. Each point is a median for one input.

For Fig.~\ref{fig:gpu}(b), both implementations use the same complex double-precision trial vector and synthetic left and right environments (NumPy seed 842). The five local operators are \(XX,YY,ZZ,XZ,ZX\). We use quimb~1.16.0 with CuPy. With the inputs resident on the device, we record the peak live allocation in a fresh CuPy memory pool during setup and two successive applications. This excludes allocations outside the pool. We check each output against a separate contraction with explicitly projected operators. The relative norm of the difference stays below \(1.5\times10^{-15}\) for both implementations over all nine bond dimensions.

\end{appendix}


\end{document}